%% file: RFSoC-UE_v10.5.tex
\documentclass[conference,letterpaper]{IEEEtran}
\input{preamble.tex}

\begin{document}
\input{frontmatter/title.tex}

\input{frontmatter/abstract.tex}

\input{sections/01-introduction.tex}

\input{sections/02-overview.tex}

\input{sections/03-design.tex}

\input{sections/04-ai-assisted-design-and-verification.tex}

\input{sections/05-implementation.tex}

\input{sections/06-evaluation.tex}

\input{sections/07-discussion-and-limitations.tex}

\input{sections/08-related-work.tex}

\input{sections/09-conclusion.tex}

\input{sections/acknowledgment.tex}

\begingroup
\raggedright
\bibliographystyle{IEEEtran}
\bibliography{RFSoC-UE_refs}
\endgroup

\input{appendix/appendix.tex}

\end{document}

%% file: preamble.tex
\usepackage{cite,amsmath,booktabs,array,tabularx,graphicx,url}
\usepackage[scaled=.94]{helvet}
\usepackage{microtype}
\usepackage{tikz}
\usetikzlibrary{arrows.meta,calc}
\renewcommand{\abstractname}{\textup{Abstract}}
\renewcommand{\IEEEkeywordsname}{\textup{Index Terms}}
\usepackage[hidelinks,bookmarksnumbered]{hyperref}
\makeatletter
\renewcommand{\thesection}{\arabic{section}}
\renewcommand{\thesubsection}{\thesection.\arabic{subsection}}
\renewcommand{\thesectiondis}{\thesection}
\renewcommand{\thesubsectiondis}{\thesubsection}
\renewcommand{\section}{\@startsection{section}{1}{\z@}{-2.5ex plus -.5ex minus -.2ex}{1.2ex plus .2ex}{\normalfont\fontsize{13}{15}\selectfont\bfseries\raggedright}}
\renewcommand{\subsection}{\@startsection{subsection}{2}{\z@}{-2.0ex plus -.3ex minus -.2ex}{.85ex plus .2ex}{\normalfont\fontsize{11}{12.5}\selectfont\bfseries\raggedright}}
\makeatother
\hypersetup{pdftitle={RFSoC-UE: An Open-Source Self-Contained 5G UE},
 pdfauthor={Qiang Liu},pdfsubject={IEEE conference manuscript v10.5. A self-contained 5G NR UE.}}

\newcommand{\us}{\,\mu\mathrm{s}}
\newcommand{\rate}[1]{\mbox{#1\,Mbit/s}}

\newcommand{\tblsetup}{\centering\footnotesize\renewcommand{\arraystretch}{1.12}\setlength{\tabcolsep}{3.1pt}}

\definecolor{ink}{HTML}{192E42}
\definecolor{edge}{HTML}{46596B}
\definecolor{soft}{HTML}{FDF0DA}
\definecolor{firm}{HTML}{DEF2E9}
\definecolor{logic}{HTML}{E1EEFA}
\definecolor{radio}{HTML}{F0EBF7}
\definecolor{ext}{HTML}{F2F4F6}
\definecolor{navy}{HTML}{175C92}
\definecolor{teal}{HTML}{006851}
\definecolor{rust}{HTML}{A04A16}
\definecolor{grid}{HTML}{CBD3DA}
\newcommand{\dfont}{\sffamily\fontsize{7.55}{8.6}\selectfont}
\newcommand{\dhead}{\sffamily\bfseries\fontsize{8.1}{9.0}\selectfont}
\tikzset{
 schema/.style={x=1mm,y=1mm,font=\dfont,text=ink,draw=edge,
   every node/.style={align=center,inner sep=.65mm,outer sep=0pt}},
 unit/.style={draw=edge,fill=white,line width=.43pt,rounded corners=.75mm},
 arr/.style={draw=ink,line width=.6pt,-{Latex[length=1.55mm,width=1.15mm]}},
 exchange/.style={arr,{Latex[length=1.55mm,width=1.15mm]}-{Latex[length=1.55mm,width=1.15mm]}},
 control/.style={arr,dash pattern=on 1.5mm off .8mm},
 head/.style={font=\dhead,anchor=west},
 guide/.style={draw=grid,line width=.4pt}}
\newcommand{\blockat}[7]{\node[unit,minimum width=#3mm,minimum height=#4mm,
    fill=#5] (#6) at (#1,#2) {#7};}

\newcommand{\tleft}{\raggedright\arraybackslash}
\newcommand{\tabnote}[1]{\par\smallskip\noindent\begin{minipage}{\linewidth}\footnotesize\raggedright #1\end{minipage}}
\newcommand{\band}[1]{\textcolor{navy}{\textbf{#1}}}

\newcommand{\pairrate}[2]{\mbox{#1/#2\,Mbit/s}}

%% file: frontmatter/title.tex
\title{\emph{RFSoC-UE}: An Open-Source Self-Contained 5G UE}
\author{\IEEEauthorblockN{Qiang Liu, School of Computing, University of Nebraska--Lincoln, \href{mailto:qiang.liu@unl.edu}{qiang.liu@unl.edu}}}
\maketitle
\raggedbottom
\linespread{.955}\selectfont

%% file: frontmatter/abstract.tex
% ===== opening =====
\begin{abstract}
In this paper, we present RFSoC-UE, a self-contained 5G New Radio user equipment (UE) that integrates the radio transceiver, baseband modem, protocol stack, and IP applications on a single radio-frequency system-on-chip (RFSoC) board. We partition the processing functions across protocol layers among the programmable logic, real-time Arm Cortex-R5F cores, and application-class Arm Cortex-A53 cores according to their computational complexity, timing requirements, and programmability needs. We propose an AI-assisted development pipeline for the incremental implementation and verification of hardware processing blocks, using OpenAirInterface (OAI) as an executable reference in simulation and, for selected physical layer and medium access control functions, during live network operation. We evaluate RFSoC-UE at channel bandwidths of 40 and 100\,MHz in a standalone 5G network with an OAI O-DU, a commercial O-RU, and an external 10\,MHz reference. At 40\,MHz, RFSoC-UE achieves mean single-layer TCP throughputs of 132.9\,Mbit/s on the downlink and 26.2\,Mbit/s on the uplink, comparable to those of a commercial off-the-shelf smartphone. Moreover, RFSoC-UE achieves a mean idle round-trip time (RTT) of 21.7\,ms, comparable to the commercial smartphone's 20.9\,ms and 21\% lower than the 27.5\,ms measured on the USRP X300-based OAI UE. We release the source code of RFSoC-UE at \mbox{\url{https://github.com/int-lab/rfsoc-ue-public}}.
\end{abstract}


%% file: sections/01-introduction.tex
\section{Introduction}
\label{sec:intro}

% ===== fig_arch =====
% Declare early in the first column to place the full-width architecture on page 2.
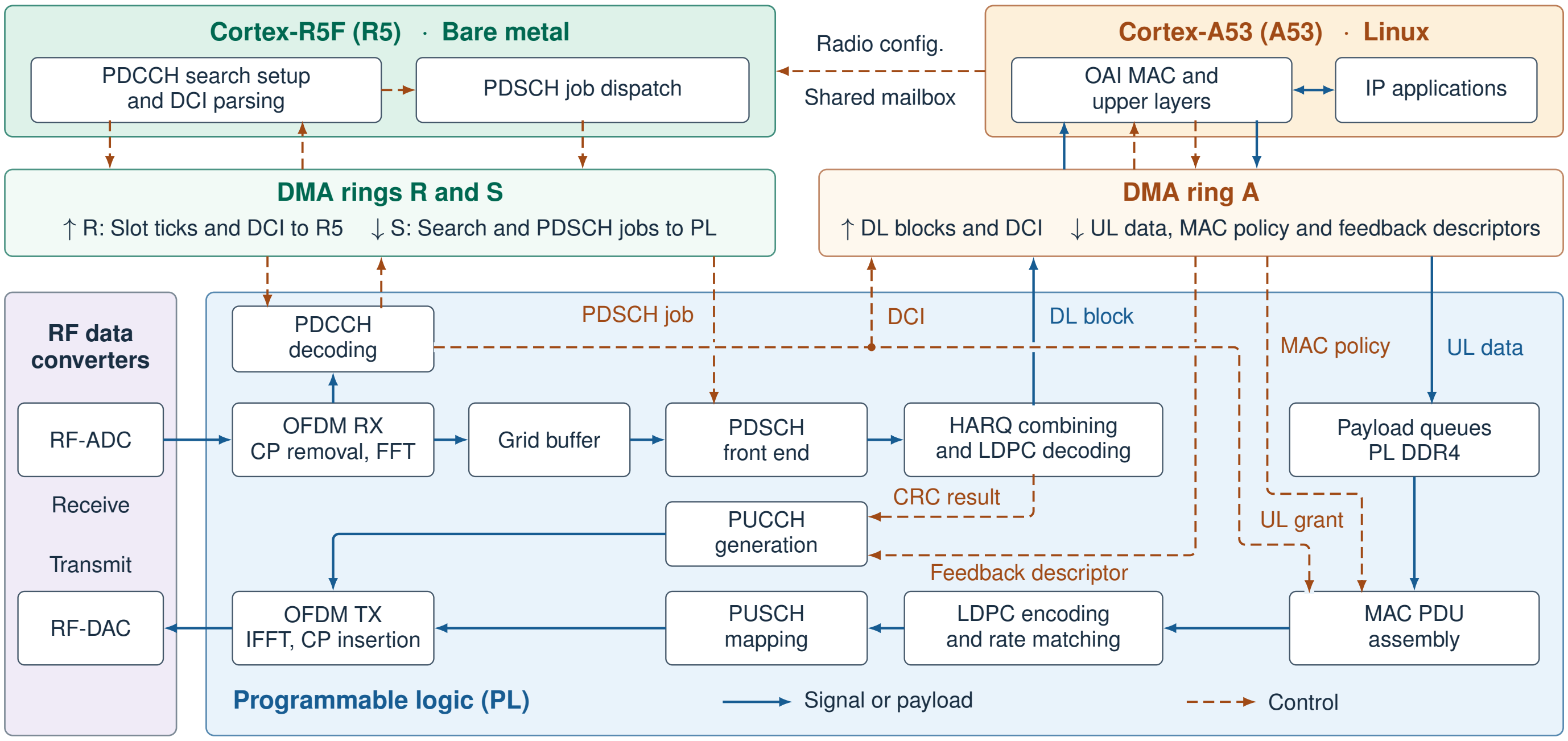
\begin{figure*}[!t]
\centering
\resizebox{\textwidth}{!}{%
\input{figures/fig01-architecture.tex}%
}
\caption{RFSoC-UE architecture. The A53 exchanges payloads and control information with the PL over DMA ring~A. The R5 dispatches downlink jobs over DMA ring~S. User payloads bypass the R5 in both directions.}
\label{fig:arch}
\end{figure*}

The emergence of open and programmable cellular platforms has significantly broadened the scope of experimental research on 5G radio access networks (RANs) and emerging 6G systems. As the performance of cellular networks is jointly determined by the radio resource allocation at base stations and the corresponding signal processing and protocol operations at user equipment (UE), end-to-end experimentation often necessitates programmability at both ends of the radio link. Commercial UEs provide a valuable reference for end-to-end network evaluation by integrating high-performance radio transceivers, baseband modems, and protocol stacks within a compact form factor. Despite the availability of source code licenses for certain UE protocol stacks~\cite{wisig}, researchers generally have limited access to the physical layer (PHY) and medium access control (MAC) implementations of commercial UEs. While diagnostic frameworks such as MobileInsight~\cite{mobile,mi5g} enable researchers to examine selected protocol exchanges, modifying the corresponding signal processing algorithms and protocol procedures requires access to the underlying modem implementation.

% ===== tab_features =====
\begin{table}[!t]
\caption{RFSoC-UE capabilities and performance}
\label{tab:features}
\tblsetup
\begin{tabularx}{\columnwidth}{@{}>{\tleft\bfseries}p{.228\columnwidth}>{\tleft}X@{}}
\toprule
Feature & \textbf{Configuration or performance}\\
\midrule
Platform & RFSoC~4$\times$2 (XCZU48DR), one transmit and one receive chain, one spatial layer.\\
Air interface & Standalone 5G NR, n78, TDD, 30\,kHz subcarrier spacing.\\
Bandwidth & 40 and 100\,MHz with 106 and 273 physical resource blocks (PRBs), respectively.\\
Downlink & Blind PDCCH decoding, up to 256-QAM, HARQ soft combining, two LDPC decoders.\\
Uplink & MAC PDU assembly in hardware, up to 64-QAM, one LDPC encoder, PUCCH formats 0 and 2, random access.\\
Slot control & Two 500\,MHz Cortex-R5F cores in lockstep running bare-metal firmware.\\
Protocols & OAI v3.0.0 on four 1.2\,GHz Cortex-A53 cores running PYNQ Linux.\\
Interconnect & Two DMA cores, four directional queues in PS DDR4 and a configuration mailbox.\\
Timing & External 10\,MHz reference and frame alignment from the serving cell.\\
Interfaces & SSH, OLED, local IP applications, airplane mode and experimental Ethernet forwarding.\\
Measurements & Hardware timestamps for grants and blocks, with per-slot counter snapshots.\\
FPGA & 262,182 LUTs, 61 UltraRAMs, 3 of 8 SD-FEC units.\\
\bottomrule
\end{tabularx}\par
\vspace{1.5pt}
\setlength{\tabcolsep}{2pt}%
\begin{tabular*}{\columnwidth}{@{\extracolsep{\fill}}lcccc@{}}
\toprule
& \multicolumn{2}{c}{\textbf{40\,MHz}} & \multicolumn{2}{c}{\textbf{100\,MHz}}\\
\cmidrule(lr){2-3}\cmidrule(lr){4-5}
\textbf{Single layer} & \textbf{RFSoC-UE} & \textbf{Smartphone} & \textbf{RFSoC-UE} & \textbf{Smartphone}\\
\midrule
TCP DL/UL & 132.9/26.2 & 124.8/25.9 & 184.3/56.4 & 260.3/66.2\\
Idle RTT (ms) & 21.7 & 20.9 & 21.0 & 20.7\\
\bottomrule
\end{tabular*}
\tabnote{\textbf{Mean TCP throughput} (Mbit/s) and mean idle RTT. TCP trials ran separately by direction (one smartphone upload at 100\,MHz).}
\end{table}

Software-defined UEs, such as OpenAirInterface (OAI) nrUE~\cite{oai,oaifeatures,nrue} and srsUE~\cite{srsue}, address these limitations by providing researchers with source-level access to both baseband signal processing algorithms and protocol implementations. A typical software-defined UE employs a host computer to perform baseband processing and execute the UE protocol stack, while interfacing with a Universal Software Radio Peripheral (USRP) through the continuous exchange of in-phase and quadrature (I/Q) samples~\cite{ara,lin}. More recently, \texttt{uhd-rfsoc}~\cite{uhd} has extended the USRP Hardware Driver (UHD) interface to off-the-shelf radio-frequency system-on-chip (RFSoC) boards, enabling existing software-defined UEs to operate with RFSoC-based radio transceivers without modifying the host applications. Despite the increased flexibility in radio hardware selection, the execution of baseband processing and protocol procedures on an external host computer necessitates a high-bandwidth communication interface to sustain the continuous transfer of I/Q samples at the radio sampling rate, irrespective of the volume of user traffic scheduled for the UE.

An RFSoC integrates high-speed radio-frequency data converters, field-programmable gate array (FPGA) fabric, and an Arm-based processing system (PS) on a single chip~\cite{board,ds889}. The programmable logic (PL) supports continuous, high-throughput baseband processing and precise hardware control over the timing of sample transmission, independently of operating system scheduling. However, realizing a self-contained and programmable UE on an RFSoC presents two closely related design challenges. First, the limited computational capacity of the embedded Arm cores, together with the finite logic and memory resources of the FPGA, makes it challenging to satisfy the stringent real-time processing requirements of the PHY and MAC while accommodating the concurrent execution of upper-layer protocols and user applications. Second, experimental research on cellular networks often requires frequent modifications to the signal processing algorithms and protocol procedures of the UE. As modifications to the FPGA implementation may require hardware resynthesis, placement and routing, and bitstream regeneration, the substantial compilation overhead can significantly hinder the iterative development and experimental evaluation of new algorithms and protocols.

To address these challenges, we present \textbf{RFSoC-UE}, a self-contained 5G New Radio (NR) UE that integrates the radio transceiver, downlink and uplink baseband processing, the OAI protocol stack, and IP applications on a single RFSoC~4$\times$2 board. As summarized in Table~\ref{tab:features}, RFSoC-UE operates in a 5G standalone network without an external baseband computer and supports both 40 and 100\,MHz channels in band n78 using the same FPGA bitstream, firmware, and UE executable.

In designing RFSoC-UE, we partition the processing functions across protocol layers according to their computational complexity, timing requirements, and programmability needs. Specifically, we exploit the inherent hardware parallelism of the PL to accommodate the computationally intensive PHY processing and time-critical MAC operations while maintaining precise control over the timing of signal transmission independently of Linux scheduling. As the radio resources allocated to the UE vary from slot to slot, we employ bare-metal firmware on the Arm Cortex-R5F subsystem to interpret downlink scheduling assignments and dispatch the corresponding decoding jobs before the buffered resource grid expires. To preserve the programmability of RFSoC-UE, we decouple the protocol policies from their time-critical execution in hardware and retain the MAC policies and upper-layer protocols in OAI, which runs alongside IP applications on the four Arm Cortex-A53 cores under standard Linux.

The main contributions of this paper are summarized as follows.
\begin{itemize}
\item \textbf{A self-contained, programmable 5G NR UE.} We present RFSoC-UE, a single-board 5G UE based on the open-source OAI protocol stack. The FPGA bitstream implements the time-critical lower-layer processing for deterministic sample timing, while the software implementation of MAC policies and upper-layer protocols enables researchers to extend the UE without resynthesizing the hardware. We release RFSoC-UE as open source at \mbox{\url{https://github.com/int-lab/rfsoc-ue-public}}.
\item \textbf{An AI-assisted pipeline for incremental development and verification.} We use an AI coding agent to implement selected PHY and MAC functions in hardware and automate the FPGA build through bitstream generation. We retain OAI as an executable reference during integration. In verifying uplink MAC PDU assembly, for instance, we compare the PDUs assembled by OAI and the PL byte for byte on the same grants and with the same data available for multiplexing.
\item \textbf{Over-the-air evaluation on a 5G standalone network.} We evaluate RFSoC-UE using an OAI central unit, a modified OAI distributed unit, and a commercial Benetel O-RAN radio unit (O-RU). We use the same hardware and software images at 40 and 100\,MHz. At 100\,MHz, RFSoC-UE achieves mean TCP throughputs of \rate{184.3} on the downlink and \rate{56.4} on the uplink in separate trials. At the same bandwidth, RFSoC-UE maintains connectivity with concurrent offered UDP loads of \rate{200} on the downlink and \rate{40} on the uplink.
\end{itemize}

%% file: figures/fig01-architecture.tex
\begin{tikzpicture}[schema,y=-.936mm,
 box/.style={rounded corners=.9mm,line width=.5pt},
 labeltext/.style={font=\sffamily\fontsize{7.6}{8.6}\selectfont,inner sep=.3mm},
 title/.style={font=\sffamily\bfseries\fontsize{8.7}{9.4}\selectfont},
 data/.style={arr,draw=navy,line width=.8pt,rounded corners=.65mm},
 cmd/.style={arr,draw=rust,line width=.7pt,dash pattern=on 1.25mm off .64mm,rounded corners=.65mm},
 clear/.style={preaction={draw=logic!73,line width=3.2pt,solid,-}},
 junction/.style={fill=rust,draw=none,inner sep=0pt,circle,minimum size=.9mm}]
% Software and real-time control
\draw[box,draw=teal!75,fill=firm] (0,0) rectangle (88,16);
\draw[box,draw=rust!72,fill=soft] (112,0) rectangle (178,16);
\node[title,text=teal] at (44,3.45) {Cortex-R5F (R5) \enspace$\cdot$\enspace Bare metal};
\node[title,text=rust] at (145,3.45) {Cortex-A53 (A53) \enspace$\cdot$\enspace Linux};
\blockat{23}{10.3}{40}{7.4}{white}{parse}{PDCCH search setup\\and DCI parsing}
\blockat{66}{10.3}{38}{7.4}{white}{job}{PDSCH job dispatch}
\draw[cmd] (parse.east)--(job.west);
\blockat{131}{10.3}{32}{7.4}{white}{stack}{OAI MAC and\\upper layers}
\blockat{163.5}{10.3}{23}{7.4}{white}{app}{IP applications}
\draw[data,{Latex[length=1.4mm,width=1.1mm]}-{Latex[length=1.4mm,width=1.1mm]}] (stack.east)--(app.west);
\draw[cmd] (112,8)--(88,8);
\node[labeltext] at (100,4.9) {Radio config.};
\node[labeltext] at (100,11.1) {Shared mailbox};
% A ring is shown as an interface, not as a processing stage.
\draw[box,draw=teal!70,fill=firm!40] (0,20) rectangle (88,30.6);
\draw[box,draw=rust!65,fill=soft!45] (93,20) rectangle (178,30.6);
\node[title,text=teal] at (44,23) {DMA rings R and S};
\node[labeltext] at (44,27.3) {$\uparrow$ R: Slot ticks and DCI to R5 \quad $\downarrow$ S: Search and PDSCH jobs to PL};
\node[title,text=rust] at (135.5,23) {DMA ring A};
\node[labeltext] at (135.5,27.3) {$\uparrow$ DL blocks and DCI \quad $\downarrow$ UL data, MAC policy and feedback descriptors};
\draw[cmd] (12,14)--(12,20);
\draw[cmd] (34,20)--(34,14);
\draw[cmd] (66,14)--(66,20);
\draw[data] (121,20)--(121,14);
\draw[cmd] (129,20)--(129,14);
\draw[cmd] (136,14)--(136,20);
\draw[data] (143,14)--(143,20);
% Downlink and uplink
\draw[box,draw=navy!72,fill=logic!73] (23,35) rectangle (178,89.1);
\draw[box,draw=edge!70,fill=radio] (0,35) rectangle (19.6,89.1);
\node[font=\dhead] at (9.8,41.6) {RF data\\converters};
\blockat{9.8}{53}{16.6}{8.4}{white}{adc}{RF-ADC}
\blockat{9.8}{76}{16.6}{8.4}{white}{dac}{RF-DAC}
\node[labeltext] at (9.8,60.9) {Receive};
\node[labeltext] at (9.8,68.2) {Transmit};
\blockat{37.5}{40.7}{23}{7.5}{white}{dc}{PDCCH\\decoding}
\blockat{37.5}{53}{23}{8.4}{white}{rx}{OFDM RX\\CP removal, FFT}
\blockat{62.2}{53}{18.4}{8.4}{white}{grid}{Grid buffer}
\blockat{87}{53}{23}{8.4}{white}{front}{PDSCH\\front end}
\blockat{117.5}{53}{29.5}{8.4}{white}{decode}{HARQ combining\\and LDPC decoding}
\blockat{161}{53}{28.5}{8.4}{white}{queue}{Payload queues\\PL DDR4}
\blockat{161}{76}{28.5}{8.4}{white}{mac}{MAC PDU\\assembly}
\blockat{117.5}{76}{29.5}{8.4}{white}{ldpc}{LDPC encoding\\and rate matching}
\blockat{87}{76}{23}{8.4}{white}{map}{PUSCH\\mapping}
\blockat{37.5}{76}{23}{8.4}{white}{tx}{OFDM TX\\IFFT, CP insertion}
\blockat{87}{64.5}{23}{7.35}{white}{feedback}{PUCCH\\generation}
\foreach \a/\b in {adc/rx,rx/grid,grid/front,front/decode,queue/mac,mac/ldpc,ldpc/map,map/tx,tx/dac}
  \draw[data] (\a)--(\b);
\draw[data] (rx.north)--(dc.south);
\draw[data] (feedback.west)-|(tx.north);
\draw[cmd] (30,30.6)--(30,36.95);
\draw[cmd] (43,36.95)--(43,30.6);
\draw[cmd] (81,30.6)--(81,48.8);
\node[labeltext,anchor=east,text=rust] at (79,37.9) {PDSCH job};
\draw[data] (117.5,48.8)--(117.5,30.6);
\node[labeltext,anchor=west,text=navy] at (119,37.9) {DL block};
\draw[data] (163,30.6)--(163,48.8);
\node[labeltext,anchor=west,text=navy] at (164.4,41.7) {UL data};
\draw[cmd] (136,30.6)--(136,67.1)--(98.5,67.1);
\node[labeltext,text=rust] at (117,69.45) {Feedback descriptor};
\draw[cmd] (117.5,57.2)--(117.5,62.4)--(98.5,62.4);
\node[labeltext,text=rust] at (107.6,59.95) {CRC result};
\draw[cmd,clear] (49,41.7)--(141,41.7)--(141,65.8)--(149,65.8)--(149,71.8);
\draw[cmd] (99,41.7)--(99,30.6);
\node[junction] at (99,41.7) {};
\node[labeltext,anchor=west,text=rust] at (100.5,37.9) {DCI};
\node[labeltext,text=rust] at (148.15,63.0) {UL grant};
\draw[cmd] (144.2,30.6)--(144.2,59.6)--(155,59.6)--(155,71.8);
\node[labeltext,text=rust] at (152,41.7) {MAC policy};
\node[title,text=navy,anchor=west] at (25.4,85) {Programmable logic (PL)};
\draw[data] (82,85)--(90,85);
\node[labeltext,anchor=west] at (91,85) {Signal or payload};
\draw[cmd] (135,85)--(143,85);
\node[labeltext,anchor=west] at (144,85) {Control};
\end{tikzpicture}%

%% file: sections/02-overview.tex
\section{RFSoC-UE Overview}
\label{sec:overview}

% ===== fig_partition =====
\begin{table*}[!t]
\caption{Processing responsibilities in RFSoC-UE}
\label{tab:partition}
\centering
\begin{tikzpicture}[schema]
\fill[ext] (0,0) rectangle (26,-69.8);
\fill[logic] (26,0) rectangle (81,-6.5);
\fill[firm] (81,0) rectangle (124,-6.5);
\fill[soft] (124,0) rectangle (177,-6.5);
% Four taller rows allow a two-line description at the same font size.
\foreach \i/\topedge/\bottomedge in {1/6.5/11.2,2/11.2/15.9,3/15.9/20.6,4/20.6/28.2,5/28.2/35.8,6/35.8/40.5,7/40.5/48.1,8/48.1/55.7,9/55.7/60.4,10/60.4/65.1,11/65.1/69.8}{
  \ifodd\i\relax\else\fill[ext!55] (26,-\topedge) rectangle (177,-\bottomedge);\fi
  \coordinate (row\i) at (0,{-(\topedge+\bottomedge)/2});
}
\foreach \x in {26,81,124} \draw[guide] (\x,0) -- (\x,-69.8);
\foreach \y in {11.2,15.9,20.6,28.2,35.8,40.5,48.1,55.7,60.4,65.1} \draw[guide] (0,-\y) -- (177,-\y);
\foreach \y in {0,-6.5,-69.8} \draw[edge,line width=.55pt] (0,\y) -- (177,\y);
\node[head] at (1,-3.25) {Function};
\node[font=\dhead,text=navy] at (53.5,-3.25) {PL and dedicated hardware};
\node[font=\dhead,text=teal] at (102.5,-3.25) {Cortex-R5F (bare metal)};
\node[font=\dhead,text=rust] at (150.5,-3.25) {Cortex-A53 (Linux)};
\newcommand{\tierrow}[5]{%
  \node[anchor=west,font=\dfont\bfseries] at ([xshift=1mm]row#1) {#2};
  \node at ([xshift=53.5mm]row#1) {#3};
  \node at ([xshift=102.5mm]row#1) {#4};
  \node at ([xshift=150.5mm]row#1) {#5};}
\tierrow{1}{RF and OFDM}{RF conversion and OFDM processing}{---}{Converter configuration}
\tierrow{2}{Timing}{Sample counters and timed transmission}{Downlink slot dispatch}{Frame alignment and frequency check}
\tierrow{3}{Cell acquisition}{I/Q capture and SSB extraction}{---}{Cell search and broadcast decoding}
\tierrow{4}{PDCCH}{Candidate search and DCI decoding}{Search setup and\\downlink DCI parsing}{Grant processing in MAC}
\tierrow{5}{PDSCH}{Grid buffering, equalization,\\HARQ combining and decoding}{Resource allocation parsing\\and job dispatch}{Transport block delivery to MAC}
\tierrow{6}{Measurements}{CSI-RS and CSI-IM accumulation}{---}{SSB power and CSI reporting}
\tierrow{7}{PUSCH}{MAC PDU assembly, HARQ storage,\\encoding and mapping}{---}{Payload staging and packing policy}
\tierrow{8}{PUCCH}{CRC-based HARQ-ACK insertion\\and waveform generation}{---}{Feedback positions, SR and CSI}
\tierrow{9}{PRACH and SRS}{Sequence generation and mapping}{---}{Random access and SRS configuration}
\tierrow{10}{Protocols and IP}{---}{---}{OAI protocol stack and applications}
\tierrow{11}{Telemetry}{Slot, block and transmission records}{Dispatch statistics}{Logging and reference comparison}
\end{tikzpicture}
\tabnote{A dash indicates no assigned processing stage. The R5 uses OAI routines for downlink dispatch. The A53 dispatches jobs for slots that the R5 declines.}
\end{table*}

Fig.~\ref{fig:arch} shows the path between the RF data converters and the IP applications on the RFSoC~4$\times$2 board. After RFSoC-UE acquires the serving cell, authenticates with the 5G core, and establishes a data session, applications access the network through a Linux interface. In steady state, the PL processes the continuous stream of I/Q samples and releases each uplink sample according to its transmit counter.

The four Cortex-A53 cores (A53) run OAI, which maintains the radio connection and exchanges user data and control information with the PL over direct memory access (DMA) ring~A. For downlink dispatch, we use the two Cortex-R5F cores operating in lockstep (R5). OAI supplies the relevant radio configuration to the R5 through a shared-memory mailbox whenever the configuration changes. Between updates, the R5 can act directly on the slot indications and downlink assignments it receives from the PL over ring~R, even if Linux has yet to service ring~A.

On the downlink, the PL buffers the received symbols while decoding the assignment and sends a copy of the assignment to each processor. The R5 specifies the assigned symbols and resource blocks in a job that it submits to the PL over ring~S. While the PL retrieves these resources from the grid and decodes the block, OAI can prepare the feedback descriptor and submit it over ring~A. For retransmissions, the PL combines the soft bits across transmissions of the same block prior to LDPC decoding. The PL uses the decoding result locally to generate feedback and passes successfully decoded blocks to OAI.

On the uplink, the UE can buffer data from the logical channels before the serving base station (gNB) specifies the transport block size. OAI transfers the data and the logical-channel priorities to the PL over ring~A. Upon receiving a grant for a new transmission, the PL assembles a MAC protocol data unit (PDU) of the granted size according to these priorities. For a retransmission, the PL retrieves the saved PDU even if the priorities have since changed. In either case, the PL performs LDPC encoding and rate matching and maps the modulated symbols to the assigned uplink resources for waveform generation.

In the throughput experiments, we run the traffic applications directly on the A53. Alternatively, an Ethernet client can use RFSoC-UE as a router in an experimental forwarding mode. We configure the subscriber credentials and carrier frequencies via SSH (Appendix~\ref{app:settings}) and use the \texttt{ue20} service for cell search, registration, and airplane mode. The OLED displays the connection status and IP address. The UE may obtain this address before all hardware functions are active. We therefore initiate traffic upon the separate \texttt{READY} indication from \texttt{ue20}.

%% file: sections/03-design.tex
% ===== design =====
\section{RFSoC-UE Design}
\label{sec:design}
\textbf{Design challenges.}
We design RFSoC-UE to support single-layer NR operation with one transmit and one receive chain at channel bandwidths of up to 100\,MHz. A fundamental challenge in realizing such a self-contained UE is to satisfy the stringent processing deadlines imposed by the serving cell while preserving the programmability of the protocol stack and reserving sufficient computational resources on the embedded Arm cores for user applications. Even in this $1\times1$ configuration, the memory bandwidth required to deliver the continuous I/Q sample stream to software is dictated by the radio sampling rate, irrespective of the traffic scheduled for the UE. At 100\,MHz, the I and Q components each occupy 16 bits. The resulting data rate in each direction is $122.88$\,MS/s $\times\,32$ bits per sample, or approximately 3.93\,Gbit/s excluding transport overhead, even in unscheduled slots. To alleviate this bandwidth demand, we confine continuous sample processing to the PL following cell acquisition and transfer selected measurements and decoded data to the PS.

The storage requirement at the receiver depends on how long we need to retain each intermediate result. At 30\,kHz subcarrier spacing with normal cyclic prefix, a slot of 14 orthogonal frequency-division multiplexing (OFDM) symbols lasts $500\us$~\cite[Table~4.3.2-1]{phy}. By the time we decode the assignment of a UE, we may already have received some of the symbols carrying its data. We must therefore dispatch the job while the grid is still available and sufficiently early to complete decoding by the scheduled feedback occasion. For hybrid automatic repeat request (HARQ) combining, however, we may need the soft bits of the same block several transmissions later.

\subsection{Hardware--Software Partitioning}\label{sec:partition}
To meet the processing deadlines of the serving cell while retaining software control of the UE, we partition the processing among the PL, the R5 and the A53 according to where the inputs to each function first become available and how soon the next stage requires its output (Table~\ref{tab:partition}). For instance, at 100\,MHz, the UE continuously processes 61,440 complex samples per $500\us$ slot regardless of whether the gNB schedules a downlink transmission. We exploit the hardware parallelism of the PL for such data-intensive operations, while assigning configuration-dependent and latency-sensitive control procedures to the bare-metal R5 and retaining higher-layer protocol processing on the A53.

The difficulty is that, while the resource grid resides in the PL, the radio configuration needed to interpret an assignment resides in OAI on the A53. If we were to consult OAI upon reception of each assignment, Linux scheduling delays would reduce the time available to dispatch the job before the grid expires. In fact, the R5 needs only a subset of the radio configuration to identify the resources to decode. We export this subset to the bare-metal R5 and the relevant control parameters to the PL. The R5 can then set up the control channel search and issue receive jobs directly to the PL without maintaining a second copy of the bearer and connection state.

In allocating memory for the receiver, we found that the two banks of soft bits for even one HARQ process would exceed the entire UltraRAM of the device (3.76\,MB versus 2.95\,MB). We therefore use the DDR4 attached to the PL. While we used 16 processes in our experiments, we provisioned buffers for 32 processes and one broadcast context, accounting for approximately 124\,MB of the 220.6\,MB reserved for soft buffering. We estimate a bandwidth demand of 0.86\,GB/s at full load and 2.6\,GB/s if we have to combine every block. The 64-bit DDR4 interface operating at 2,400\,MT/s has a theoretical peak bandwidth of 19.2\,GB/s, which we share with the uplink queues.

\subsection{Downlink Processing in Programmable Logic}
We implement the downlink PHY in the PL, from OFDM demodulation of the received I/Q samples to the delivery of decoded transport blocks to OAI. The receiver searches the physical downlink control channel (PDCCH) for assignments to the UE and recovers the corresponding data from the physical downlink shared channel (PDSCH). For each valid downlink assignment, the PL forwards the downlink control information (DCI) to the R5 and the A53 over DMA rings~R and~A, respectively. The R5 can thus dispatch a decoding job while OAI updates the corresponding MAC state.

By the time the R5 issues the job, we may already have received several of the OFDM symbols carrying the data. The PL can, however, remove the cyclic prefix (CP) and perform the fast Fourier transform (FFT) as soon as each symbol arrives, since neither operation depends on the assignment. We therefore use the local sample counter to initiate reception at each slot boundary and branch the receive datapath at the FFT output (Fig.~\ref{fig:allocation}(a)). While writing successive symbols into the grid buffer, the PL extracts the control resource set (CORESET) from the same output, estimates the channel and blind-decodes the configured PDCCH candidates using a polar decoder~\cite[clause 7.3]{coding}. Once the job arrives, the PL can retrieve the assigned resource elements even if their reception preceded the decoding of the assignment.

For the selected resources, the PL estimates the channel, equalizes the received symbols and demaps them to log-likelihood ratios (LLRs). Following descrambling and rate recovery, we retain the LLRs in PL DDR4 so that we can combine successive transmissions of a block without retaining the original grid. We implement low-density parity-check (LDPC) decoding~\cite[clause 7.2]{coding} with early termination~\cite{fec} on two of the eight soft-decision forward error correction (SD-FEC) units of the XCZU48DR~\cite{ds889}. The cyclic redundancy check (CRC) result is available locally for HARQ feedback. For channel state information (CSI) reporting, we accumulate reference-signal and interference measurements per resource block in the PL. OAI derives the channel quality and rank indicators from these sums and measures the synchronization signal block (SSB) power from selected resource elements.

% ===== fig_allocation =====
\begin{figure}[!t]
\centering
\input{figures/fig02-processing-paths.tex}
\caption{Processing paths in Fig.~\ref{fig:arch}. (a) The PL buffers symbols while the R5 dispatches a PDSCH job over ring~S. (b) The A53 supplies data and MAC policy over ring~A. Retransmissions reuse the saved MAC PDU.}
\label{fig:allocation}
\end{figure}
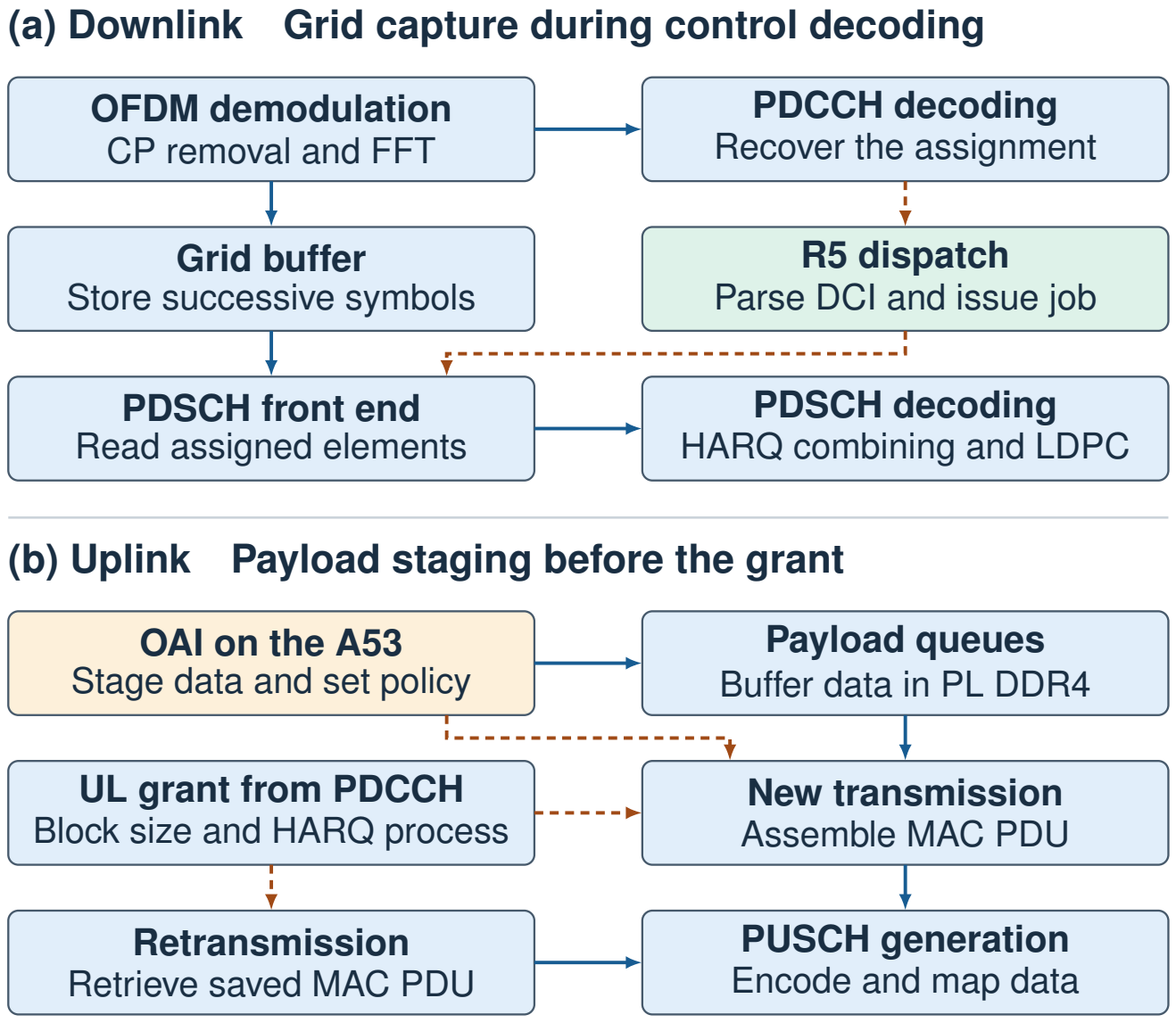

\begin{figure*}[!t]
\centering
% ===== fig_timeline =====
\begin{minipage}[t]{\columnwidth}\vspace{0pt}
\centering
\input{figures/fig03-job-admission.tex}
\caption{PDSCH job admission at 30\,kHz subcarrier spacing. The latest R5 job in the acceptance run reached the PL during grid capture. The measured margin applies only to job admission.}
\label{fig:timeline}
\end{minipage}%
\hfill%
% ===== fig_sync =====
\begin{minipage}[t]{\columnwidth}\vspace{0pt}
\centering
\input{figures/fig04-synchronization.tex}
\caption{RFSoC-UE synchronization. The GPSDO supplies the frequency reference. OAI recovers the frame offset from the serving cell. Timing advance adjusts uplink sample release while preserving the slot tick for R5 dispatch. Dashed arrows indicate counter adjustments.}
\label{fig:sync}
\end{minipage}
\end{figure*}

\subsection{Uplink Processing in Programmable Logic}\label{sec:uplink}
We implement the uplink PHY and the assembly of MAC PDUs in the PL. For the physical uplink shared channel (PUSCH), the PL multiplexes data from the logical channels with MAC control elements, encodes the resulting transport block and generates the OFDM waveform. We also implement the physical uplink control channel (PUCCH) and the generation of physical random access channel (PRACH) preambles and sounding reference signals (SRS) in the PL. OAI retains control over logical-channel prioritization, the content of control reports and the scheduling of PRACH and SRS.

On the uplink, we can transfer the data of the logical channels to the PL well before we know how many bytes the gNB will schedule. As shown in Fig.~\ref{fig:allocation}(b), OAI stages the data in PL DDR4 and supplies a packing table specifying the logical-channel priorities, byte limits and reporting rules for buffer status and power headroom~\cite[clauses 5.4.3, 5.4.5, and 5.4.6]{mac}. Upon receipt of a grant for a new transmission, the PL can thus assemble a MAC PDU of the granted size without waiting for Linux to schedule the thread responsible for payload transfer. Because the PL has both the staged data and the packing policy, it can act on the uplink grant without a separate dispatch from the R5. The PL saves a copy of the PDU for the corresponding HARQ process. For a retransmission, it retrieves this copy even if OAI has since changed the priorities of the logical channels.

For either type of grant, we append the transport-block CRC, segment the block and perform LDPC encoding and rate matching~\cite[clause 6.2]{coding}. We map the scrambled and modulated data and the demodulation reference signals (DM-RS) to the assigned resources~\cite[clauses 6.3.1 and 6.4.1.1]{phy}. Following the inverse FFT and CP insertion, the PL releases the samples according to the transmit counter and records a miss if they are unavailable at the scheduled instant. For HARQ feedback on the PUCCH~\cite[clause 9.2.3]{control}, OAI specifies the position of the acknowledgment bit in a descriptor that it can prepare while the PL decodes the downlink block. The PL inserts the bit locally using the CRC result. To transmit a positive acknowledgment, the PL must receive the descriptor in time and complete the CRC check successfully by the time of bit insertion.

\subsection{Real-Time Slot Processing on the Cortex-R5F}
We implement the per-slot control of downlink reception on the Cortex-R5F. For the PDCCH, we use the R5 to configure the search and interpret the DCI decoded by the PL. For the PDSCH, the R5 derives the OFDM symbols and resource blocks assigned to the UE and submits a receive job to the PL over DMA ring~S for the corresponding portion of the grid. We run the slot engine from tightly coupled memory on the bare-metal R5 and retain the dispatch procedure of OAI on the A53 for slots declined by the R5.

In configuring the PDCCH search, we take advantage of the fact that the UE knows where to search for an assignment well before it knows which resources the gNB will assign to it. We therefore store the search templates locally on the R5 and use a shared-memory mailbox to update the radio configuration whenever it changes in OAI. At each slot tick from the PL, the R5 can then prepare the search for that slot and, upon receipt of the DCI, issue the job without consulting OAI. To interpret the DCI consistently on the two processors, including after an update to the radio configuration, we compile the DCI sizing, bandwidth-part and resource allocation routines of OAI for the R5. A comparison with OAI would consequently miss an error common to both copies of these routines.

As illustrated in Fig.~\ref{fig:timeline}, the one-symbol CORESET ends approximately $36.2\us$ into a $500\us$ downlink slot. While the PL decodes the assignment and the R5 prepares the job, the PL continues to buffer the incoming symbols. The PL accepts jobs until $1{,}300\us$ after slot start. For a PDSCH ending at symbol~13, the remaining interval is $1{,}300-500=800\us$ after reception. A PDSCH in the special slot ends earlier. We measure the dispatch margin from the arrival of the job at the PL to this cutoff. In Section~\ref{sec:timing}, we examine separately the time available for decoding and feedback.

\subsection{OpenAirInterface on the Cortex-A53 Cluster}
We build OAI v3.0.0~\cite{release} from source for AArch64 to run the UE protocol stack alongside the IP applications on the four Cortex-A53 cores. We retain OAI's implementations of MAC, radio link control (RLC), packet data convergence protocol (PDCP), service data adaptation protocol, radio resource control (RRC) and non-access-stratum procedures~\cite{oaifeatures}. A software subscriber identity module provides authentication. Within OAI, we use the radio plug-in to submit jobs to the PL and deliver the decoded transport blocks to MAC. A configuration agent propagates the relevant RRC updates to the R5. In this manner, the same instance of OAI that acquires the cell and establishes the data session continues to maintain the bearers as the R5 and PL take over downlink dispatch and PHY processing.

Even after moving dispatch to the R5, we have to account for the time it takes Linux to schedule OAI on the A53. For an individual transport block, a delay in preparing the PUCCH descriptor can prevent the UE from acknowledging the block even if the PL decodes it in time. Over successive slots, we can meet the feedback deadline for every block and still accumulate a backlog at PDCP if the PL delivers the blocks faster than OAI can process them.

We use the Linux kernel distributed with PYNQ~4.0 (\texttt{6.12.40-xilinx}) without the \texttt{PREEMPT\_RT} patch. To limit interference with the time-sensitive threads of OAI, we confine interrupts and kernel housekeeping to cores~0 and~1 and run these threads at real-time priorities on the other two cores. Since a lower-priority thread holding a lock can still delay the slot thread, we use priority inheritance on shared locks. We log to RAM and bound the backlog at PDCP during downlink bursts. In Section~\ref{sec:realtime}, we examine the effects of processor affinity, priority inheritance and the backlog limit separately.

\subsection{Synchronization and Data Exchange}
We derive the slot timing of RFSoC-UE from the received downlink signal and use it to coordinate reception, transmission and job dispatch (Fig.~\ref{fig:sync}). We use the 10\,MHz output of a GPS-disciplined oscillator (GPSDO) as the frequency reference for the converter and fabric clocks and latch the pulse-per-second (PPS) output for diagnostics only. To establish the frame boundary, OAI on the A53 detects the SSB in the raw I/Q samples, decodes the broadcast channel and sets the offset of the receive counter in the PL.

At each slot boundary, we latch the counters in the PL and signal the R5 to initiate dispatch. We use the same slot tick as the time origin for the decoding, feedback and transmission records (Appendix~\ref{app:traces}). If we were to apply the timing advance commanded by the gNB~\cite[clause 4.2]{control} to the receive counter, a change in the timing of an uplink transmission would also shift the time origin of the downlink measurements. We therefore maintain a separate transmit counter and apply the adjustment only to the release of the uplink samples. The timing advance remained zero throughout the evaluation.

In exchanging data with the PL, we separate the delivery of a downlink assignment to the R5 from that of the corresponding transport block to the A53 (Fig.~\ref{fig:arch}). For instance, upon decoding an assignment, the PL writes the grant record to ring~R for the R5 and to ring~A for the A53. The R5 can thus issue the corresponding receive job over ring~S even if OAI has yet to read the grant from ring~A. We also use ring~R for the slot ticks and ring~A for the decoded blocks, measurements, uplink payloads and descriptors. We allocate the rings in PS DDR4 and retain the soft bits, queued payloads and copies of MAC PDUs in PL DDR4 for reuse on subsequent grants.

%% file: figures/fig02-processing-paths.tex
\begin{tikzpicture}[schema,arr/.append style={draw=navy,line width=.73pt,-{Latex[length=1.22mm,width=.96mm]}}]
% Both panels use a two-column grid with identical, unscaled block geometry.
\newcommand{\stagebox}[6]{%
  \node[unit,fill=#4,minimum width=39mm,minimum height=7.7mm,inner sep=0pt] (#1) at (#2,#3) {};
  \node[font=\sffamily\bfseries\fontsize{8.3}{9.2}\selectfont,inner sep=0pt] at (#2,#3+1.55) {#5};
  \node[font=\sffamily\fontsize{8.0}{9}\selectfont,inner sep=0pt] at (#2,#3-1.55) {#6};}
\newcommand{\panelhead}[2]{%
  \node[anchor=west,font=\sffamily\bfseries\fontsize{8.9}{10}\selectfont,inner sep=0pt] at (0.5,#1) {#2};}
\panelhead{76.5}{(a) Downlink\quad Grid capture during control decoding}
\stagebox{fft}{20}{69}{logic}{OFDM demodulation}{CP removal and FFT}
\stagebox{pdcch}{67}{69}{logic}{PDCCH decoding}{Recover the assignment}
\stagebox{buffer}{20}{57.9}{logic}{Grid buffer}{Store successive symbols}
\stagebox{job}{67}{57.9}{firm}{R5 dispatch}{Parse DCI and issue job}
\stagebox{select}{20}{46.8}{logic}{PDSCH front end}{Read assigned elements}
\stagebox{decode}{67}{46.8}{logic}{PDSCH decoding}{HARQ combining and LDPC}
\draw[arr] (fft)--(pdcch);
\draw[arr] (fft)--(buffer);
\draw[arr] (buffer)--(select);
\draw[control,draw=rust,dash pattern=on .66mm off .48mm] (pdcch)--(job);
\draw[control,draw=rust,dash pattern=on .66mm off .48mm] (job.south)--(67,52.35)-|(33,50.65);
\draw[arr] (select)--(decode);
\draw[guide,line width=.5pt] (.5,40.2)--(86.5,40.2);
\panelhead{36.9}{(b) Uplink\quad Payload staging before the grant}
\stagebox{oai}{20}{29.4}{soft}{OAI on the A53}{Stage data and set policy}
\stagebox{queue}{67}{29.4}{logic}{Payload queues}{Buffer data in PL DDR4}
\stagebox{grant}{20}{18.3}{logic}{UL grant from PDCCH}{Block size and HARQ process}
\stagebox{assemble}{67}{18.3}{logic}{New transmission}{Assemble MAC PDU}
\stagebox{store}{20}{7.2}{logic}{Retransmission}{Retrieve saved MAC PDU}
\stagebox{pusch}{67}{7.2}{logic}{PUSCH generation}{Encode and map data}
\draw[arr] (oai)--(queue);
\draw[control,draw=rust,dash pattern=on .66mm off .48mm] (33,25.55)--(33,23.85)-|(54,22.15);
\draw[arr] (queue)--(assemble);
\draw[control,draw=rust,dash pattern=on .66mm off .48mm] (grant)--(assemble);
\draw[control,draw=rust,dash pattern=on .66mm off .48mm] (grant)--(store);
\draw[arr] (assemble)--(pusch);
\draw[arr] (store)--(pusch);
\end{tikzpicture}%

%% file: figures/fig03-job-admission.tex
\begin{tikzpicture}[schema,x=.061mm]
% All marker positions are absolute times from the same slot origin.
\draw[navy,line width=.48pt] (36.2,29)--(36.2,33)--(94,33);
\node[anchor=west,text=navy,font=\sffamily\fontsize{8}{9}\selectfont] at (100,33) {CORESET ends at $36.2\us$};
\draw[teal,line width=.48pt] (229,21)--(229,7);
\draw[guide,dashed] (500,21)--(500,7);
\draw[rust,line width=.65pt] (1300,28)--(1300,7);
\fill[logic] (0,21) rectangle (500,28);
\fill[navy] (0,21) rectangle (36.2,28);
\fill[ext] (500,21) rectangle (1300,28);
\draw[edge,line width=.4pt] (0,21) rectangle (1300,28);
\draw[edge] (500,21)--(500,28);
\node[font=\dhead] at (268,24.5) {Grid capture};
\node[font=\dhead] at (900,24.5) {Buffered grid available};
\node[text=rust,anchor=east,font=\dhead,inner sep=0pt] at (1300,33) {Admission cutoff};
\draw[rust] (1300,31)--(1300,28);
\draw[edge] (0,21)--(0,7);
\draw[teal,{Latex[length=1.3mm]}-{Latex[length=1.3mm]},line width=.6pt] (229,11.5)--(1300,11.5);
\node[text=teal,fill=white,font=\dhead] at (812,15.4) {Minimum margin $1{,}071\us$};
\draw[edge,line width=.5pt] (0,7)--(1300,7);
\foreach \x/\lbl in {0/0,500/500,1300/{1{,}300}} {
 \draw[edge] (\x,7)--(\x,6);
 \node[font=\dfont] at (\x,3.5) {$\lbl$};}
\fill[teal] (229,7) circle[radius=.65mm];
\node[text=teal,font=\dhead] at (229,3.5) {229};
\node[anchor=west,text=teal,font=\dhead,inner sep=0pt] at (0,-1.4) {Latest R5 job at PL};
\node[anchor=east,inner sep=0pt,font=\dfont] at (1300,-1.4) {Time from slot start ($\mu$s)};
\end{tikzpicture}%

%% file: figures/fig04-synchronization.tex
\begin{tikzpicture}[schema,arr/.append style={-{Latex[length=1.35mm,width=1mm]}}]
\newcommand{\syncblock}[6]{%
  \node[unit,fill=#4,minimum width=25.6mm,minimum height=8.6mm,inner sep=0pt] (#1) at (#2,#3) {};
  \node[font=\sffamily\bfseries\fontsize{8.2}{9.1}\selectfont,inner sep=0pt] at (#2,#3+1.65) {#5};
  \node[font=\sffamily\fontsize{8.0}{9}\selectfont,inner sep=0pt] at (#2,#3-1.65) {#6};}
\syncblock{cell}{13}{34}{ext}{Serving cell}{Downlink SSB}
\syncblock{clk}{43.5}{34}{radio}{Clock generation}{Converters and PL}
\syncblock{gps}{74}{34}{ext}{GPSDO}{10 MHz reference}
\syncblock{oai}{13}{19.5}{soft}{OAI on A53}{Frame offset}
\syncblock{rx}{43.5}{19.5}{logic}{Receive counter}{Frame and slot}
\syncblock{r5}{74}{19.5}{firm}{R5 dispatch}{Slot tick}
\syncblock{ta}{13}{5}{ext}{gNB}{Timing advance}
\syncblock{tx}{43.5}{5}{logic}{Transmit counter}{Uplink timing}
\syncblock{out}{74}{5}{logic}{Sample release}{Uplink waveform}
\draw[arr] (gps)--(clk);
\draw[arr] (clk)--(rx);
\draw[arr] (cell)--(oai);
\draw[control,dash pattern=on .85mm off .55mm] (oai)--(rx);
\draw[arr] (rx)--(r5);
\draw[arr] (rx)--(tx);
\draw[control,dash pattern=on .85mm off .55mm] (ta)--(tx);
\draw[arr] (tx)--(out);
\end{tikzpicture}%

%% file: sections/04-ai-assisted-design-and-verification.tex
% ===== implementation =====
\linespread{.94}\selectfont
\section{AI-Assisted Design and Verification Pipeline}\label{sec:verify}
\begin{figure}[!t]
\centering
\input{figures/fig05-development-pipeline.tex}
\caption{AI-assisted development of a UE function. Failed checks return the block to implementation (dashed path). See Appendix~\ref{app:traces} for exceptions.}
\label{fig:flow}
\end{figure}
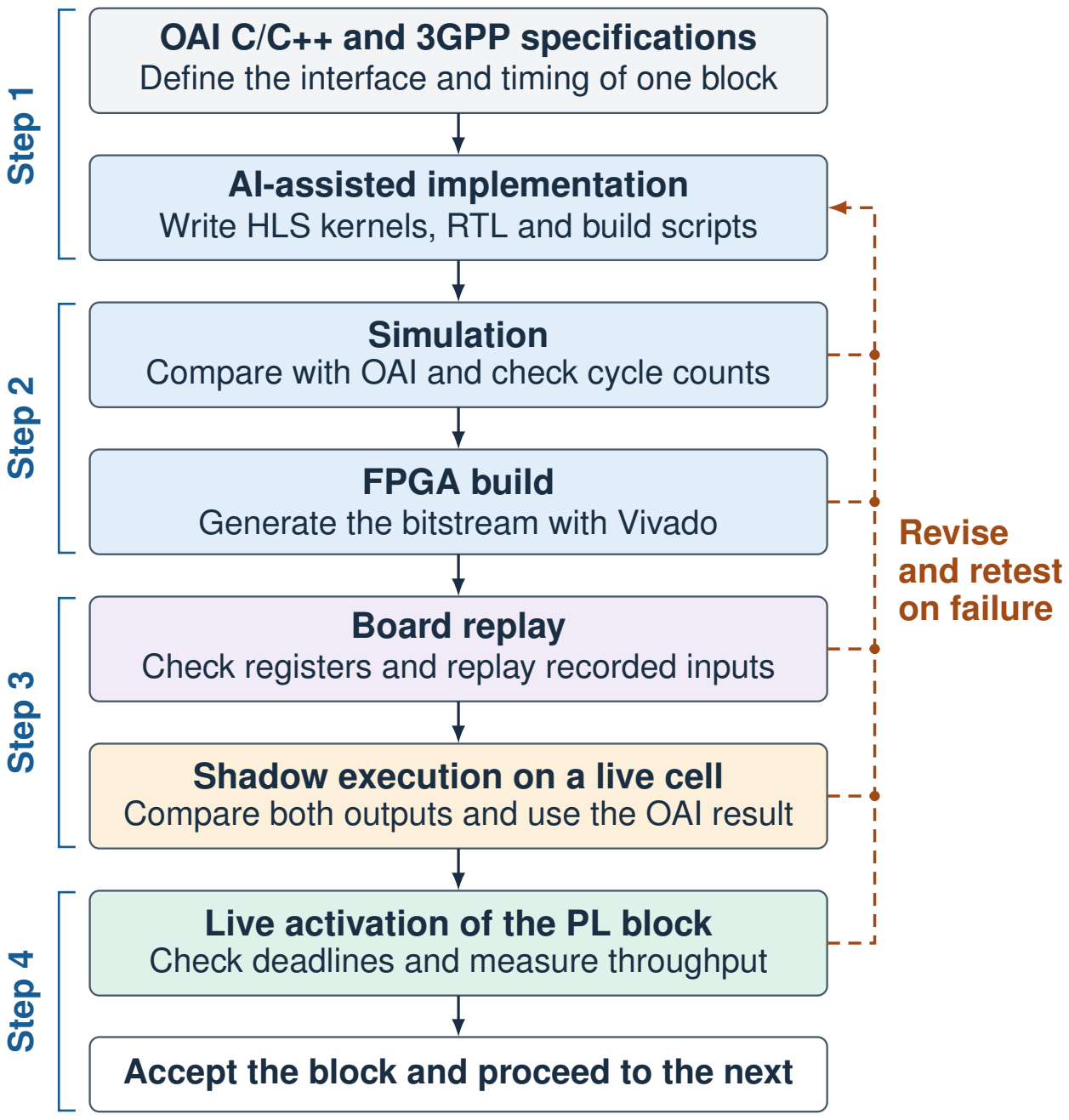

We propose an AI-assisted pipeline to develop the FPGA implementation of RFSoC-UE incrementally from the C/C++ source of OAI (Fig.~\ref{fig:flow}). For each function that we offload to the PL, we derive the specification of the processing block from the corresponding OAI routines. In comparing the two implementations on a live cell, we retain the output of OAI in the signal path so that a discrepancy in the block under test cannot alter the subsequent inputs to the reference implementation.

% ===== fig_flow =====

\subsection{AI-Assisted Development Toolchain}
\label{sec:tools}
We integrate an AI coding agent with the FPGA development toolchain to automate the implementation, synthesis, and verification of individual processing blocks. We use Claude Code as the coding agent to generate high-level synthesis (HLS) kernels, register-transfer-level (RTL) modules, and the associated build and verification scripts. AMD's ROSS agentic assistant, installed as a Claude Code plugin, provides guidance on HLS implementation and optimization. Through the batch-mode interfaces of Vitis HLS and Vivado 2025.2, the coding agent invokes C simulation, synthesis, RTL co-simulation, and FPGA implementation.

\subsection{Incremental Integration and Verification}
\label{sec:integration}
We progressively migrate individual processing functions from OAI to the RFSoC through four steps, as illustrated in Fig.~\ref{fig:flow}.

\textbf{Step 1. Functional specification and implementation.} For each function selected for offloading, we determine its input and output interfaces, processing dependencies, and timing requirements from the corresponding OAI routines and 3GPP specifications. Based on these requirements, the coding agent generates the HLS kernels and RTL modules together with the interfaces required to integrate the new block into the existing implementation.

\textbf{Step 2. Simulation and FPGA synthesis.} For each HLS kernel under test, we compare its output in C simulation with that of the corresponding OAI routine on the same test vectors. For time-critical processing paths, we additionally obtain the execution cycle counts through RTL co-simulation. Vivado integrates the synthesized cores with the RTL modules and vendor IP and generates the FPGA bitstream after placement and routing.

% ===== fig_test =====
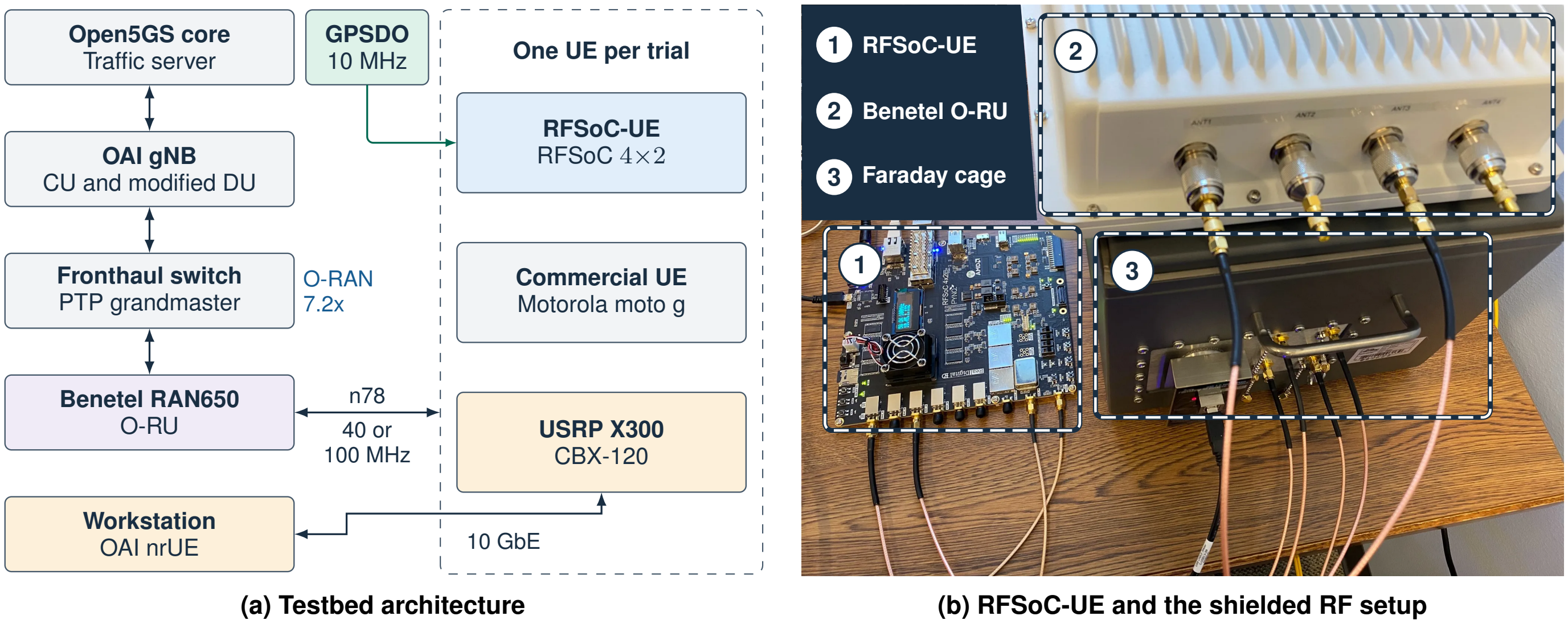
\begin{figure*}[!t]
\centering
\input{figures/fig06-testbed.tex}

\caption{Over-the-air testbed. (a) One UE at a time connects to the n78 cell. The GPSDO supplies the 10\,MHz reference to RFSoC-UE. The workstation runs OAI nrUE for the X300 trials. (b) RFSoC-UE and the Benetel RAN650 connect to separate antennas inside the Faraday cage.}
\label{fig:test}
\end{figure*}

\textbf{Step 3. Board replay and shadow execution.} After programming the RFSoC, we read back the registers and replay recorded inputs on the board. Verification on a live cell must account for the dependence of subsequent scheduling decisions on earlier transmissions. For example, repeating an uplink experiment at the same offered load does not reproduce the sequence of grants or the queue occupancies at each grant. We therefore execute both implementations concurrently on identical inputs while retaining the OAI output for transmission. For MAC PDU assembly, we require byte-for-byte agreement across at least 1,000 grants and account for missing transmissions separately.

\textbf{Step 4. Live activation and performance verification.} Upon activation, the PL assumes responsibility for the processing function previously executed by OAI. Before proceeding to the next block, we generally require ten minutes of operation without a late job or timeout and at least 95\% of the throughput measured prior to activation under the same attachment. A failed verification triggers another iteration of implementation and testing, subject to the documented exceptions in Appendix~\ref{app:traces}. We conduct the board-only acceptance test separately with the final bundle (Section~\ref{sec:eval}).

%% file: figures/fig05-development-pipeline.tex
\begin{tikzpicture}[schema,x=.925mm,y=.88mm,arr/.append style={-{Latex[length=1.4mm,width=1.07mm]}}]
\newcommand{\flowbox}[5]{%
 \node[unit,fill=#3,minimum width=57.35mm,minimum height=8.15mm,inner sep=0pt] (#1) at (31,#2) {};
 \node[font=\sffamily\bfseries\fontsize{8.35}{9.0}\selectfont,inner sep=0pt] at (31,#2+1.8) {#4};
 \node[font=\sffamily\fontsize{7.85}{8.8}\selectfont,inner sep=0pt] at (31,#2-1.8) {#5};}
\flowbox{spec}{91}{ext}{OAI C/C++ and 3GPP specifications}{Define the interface and timing of one block}
\flowbox{code}{78}{logic}{AI-assisted implementation}{Write HLS kernels, RTL and build scripts}
\flowbox{sim}{65}{logic}{Simulation}{Compare with OAI and check cycle counts}
\flowbox{bit}{52}{logic}{FPGA build}{Generate the bitstream with Vivado}
\flowbox{board}{39}{radio}{Board replay}{Check registers and replay recorded inputs}
\flowbox{shadow}{26}{soft}{Shadow execution on a live cell}{Compare both outputs and use the OAI result}
\flowbox{live}{13}{firm}{Live activation of the PL block}{Check deadlines and measure throughput}
\node[unit,minimum width=57.35mm,minimum height=5.8mm,fill=white,font=\dhead] (next) at (31,1.4) {Accept the block and proceed to the next};
\foreach \i/\yt/\yb in {1/95.5/73.5,2/69.5/47.5,3/43.5/21.5,4/17.5/-1.8}{
  \draw[navy,line width=.5pt] (-1.2,\yt)--(-2.6,\yt)--(-2.6,\yb)--(-1.2,\yb);
  \node[rotate=90,font=\dhead,text=navy] at (-5.55,{(\yt+\yb)/2}) {Step \i};}
\foreach \a/\b in {spec/code,code/sim,sim/bit,bit/board,board/shadow,shadow/live,live/next}
 \draw[arr] (\a.south)--(\b.north);
\tikzset{back/.style={draw=rust,dash pattern=on 1mm off .65mm,line width=.65pt}}
\draw[back,-{Latex[length=1.5mm]}] (live.east)--(66,13)|-(code.east);
\foreach \a in {sim,bit,board,shadow}{
 \draw[back] (\a.east)--(66,0|-\a.east);
 \fill[rust] (66,0|-\a.east) circle[radius=.4mm];}
\node[font=\dhead,align=left,anchor=west,text=rust,inner sep=0pt] at (68,46) {Revise\\and retest\\on failure};
\end{tikzpicture}%

%% file: figures/fig06-testbed.tex
% Panel (a). The architecture is rendered directly from this TikZ source.
\begin{minipage}[b]{.488\linewidth}
\centering
\resizebox{\linewidth}{!}{%
\begin{tikzpicture}[schema,arr/.append style={-{Latex[length=1.3mm,width=1mm]}},
  equipment/.style={unit,minimum width=33mm,minimum height=8.55mm,inner sep=0pt,font=\sffamily\fontsize{8.05}{9.25}\selectfont}]
\path[use as bounding box] (0,0) rectangle (87,65.25);
% (a) Logical configuration. One active UE per trial.
\node[equipment,fill=ext] (core) at (16.8,60.4) {\textbf{Open5GS core}\\Traffic server};
\node[equipment,fill=ext] (gnb) at (16.8,46.5) {\textbf{OAI gNB}\\CU and modified DU};
\node[equipment,fill=ext] (sw) at (16.8,32.6) {\textbf{Fronthaul switch}\\PTP grandmaster};
\node[equipment,fill=radio] (ru) at (16.8,18.7) {\textbf{Benetel RAN650}\\O-RU};
\node[equipment,fill=soft] (host) at (16.8,4.8) {\textbf{Workstation}\\OAI nrUE};
\foreach \a/\b in {core/gnb,gnb/sw,sw/ru}{\draw[exchange] (\a)--(\b);}
\node[anchor=west,align=left,text=navy] at (33.7,32.6) {O-RAN\\7.2x};
\draw[edge,dashed,rounded corners=1mm] (50,.25) rectangle (86.8,64.7);
\node[font=\dhead] at (68.4,59.8) {One UE per trial};
\node[equipment,minimum height=11.4mm,fill=logic] (board) at (68.4,49.5) {\textbf{RFSoC-UE}\\RFSoC $4{\times}2$};
\node[equipment,minimum height=11.4mm,fill=ext] (phone) at (68.4,32.4) {\textbf{Commercial UE}\\Motorola moto g};
\node[equipment,minimum height=11.4mm,fill=soft] (sdr) at (68.4,15.3) {\textbf{USRP X300}\\CBX-120};
\node[equipment,minimum width=14mm,fill=firm] (gpsdo) at (41.65,60.4) {\textbf{GPSDO}\\10 MHz};
\draw[arr,draw=teal,rounded corners=.7mm] (gpsdo.south) |- (board.west);
\draw[exchange] (ru.east)--(50,18.7);
\node[above,inner sep=0pt] at (41.65,19.7) {n78};
\node[below,inner sep=0pt] at (41.65,17.6) {40 or\\100 MHz};
\draw[exchange] (host.east)--(39.3,4.8)--(39.3,7.15)--(68.4,7.15)--(sdr.south);
\node[anchor=west,inner sep=0pt] at (53,4.0) {10 GbE};
\end{tikzpicture}}%
\par\smallskip
{\sffamily\bfseries\fontsize{8.9}{10}\selectfont (a) Testbed architecture\par}
\end{minipage}\hfill%
% Panel (b). The original photograph is independent of its editable labels.
\begin{minipage}[b]{.488\linewidth}
\centering
\resizebox{\linewidth}{!}{%
\begin{tikzpicture}[schema]
\path[use as bounding box] (0,0) rectangle (87,-65.25);
\node[anchor=north west,inner sep=0pt] at (0,0) {\includegraphics[width=87mm]{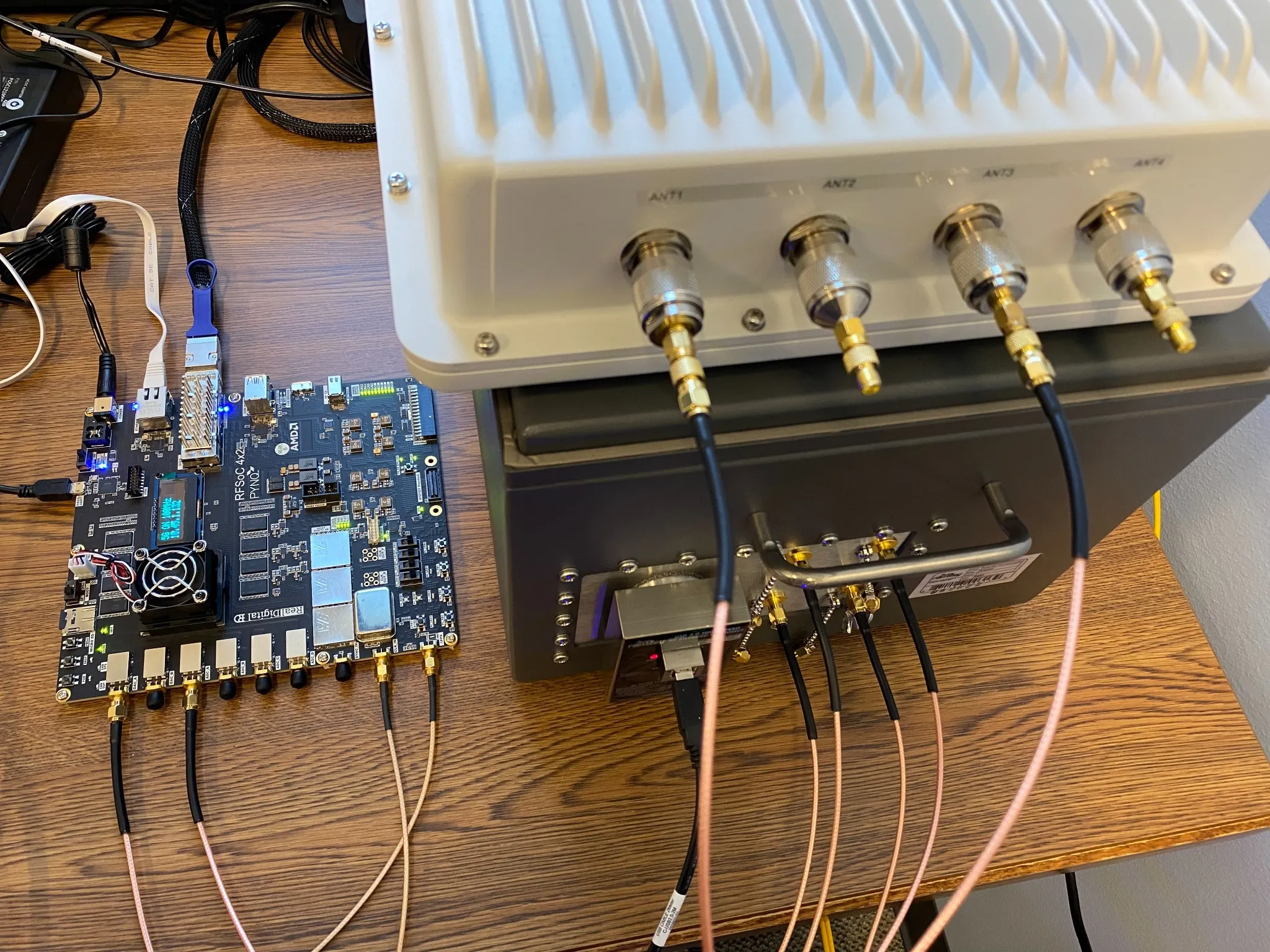}};
\begin{scope}[x=.04248046875mm,y=-.04248046875mm]
% Removable key over the cable area. No modifications to photo pixels.
\fill[ink] (0,0)--(588,0)--(632,579)--(0,579)--cycle;
\tikzset{outline/.style={draw=white,line width=.83pt,dash pattern=on 1.7mm off .85mm,
 preaction={draw=ink,line width=1.65pt},rounded corners=.85mm},
 keynum/.style={circle,inner sep=0,minimum size=4.1mm,fill=white,text=ink,font=\sffamily\bfseries\fontsize{8.5}{9}\selectfont},
 marker/.style={keynum,draw=ink,line width=.65pt,minimum size=4.8mm}}
\draw[outline] (62,599) rectangle (747,1144);
\draw[outline] (641,28) rectangle (2019,563);
\draw[outline] (789,615) rectangle (1850,1109);
\foreach \i/\vert/\title in {1/107/{RFSoC-UE},2/285/{Benetel O-RU},3/463/{Faraday cage}}{
 \node[keynum] at (87,\vert) {\i};
 \node[anchor=west,inner sep=0pt,font=\sffamily\bfseries\fontsize{7.85}{9}\selectfont,text=white] at (162,\vert) {\title};}
\node[marker] at (157,698) {1};
\node[marker] at (736,124) {2};
\node[marker] at (888,715) {3};
\end{scope}
\end{tikzpicture}}%
\par\smallskip
{\sffamily\bfseries\fontsize{8.9}{10}\selectfont (b) RFSoC-UE and the shielded RF setup\par}
\end{minipage}%

%% file: sections/05-implementation.tex
\linespread{.97}\selectfont
\section{Implementation}
\label{sec:impl}
\subsection{FPGA Bitstream}\label{sec:fpga}
We implemented both the 40 and 100\,MHz configurations of RFSoC-UE in the same bitstream. The XCZU48DR provides eight SD-FEC blocks, of which we use two for decoding and one for encoding. We use 94 streaming FIFOs to decouple the stages, e.g., at the crossings between the 245.76\,MHz downlink, 122.88\,MHz uplink and 300\,MHz memory clock domains.

We integrated 57 HLS cores with the RF data converters, two FFT cores, the SD-FEC blocks, a DDR4 controller and a DMA engine. The C++ sources for these cores comprise approximately 18,500 lines, of which we reused 1,600 from our gNB and radio unit. We used another 700 lines of Verilog, 1,200 lines of Tcl for block integration and 1,000 lines of constraints.

\subsection{Cortex-R5F Firmware}\label{sec:firmware}
We implement downlink dispatch in bare-metal firmware on the two Cortex-R5F cores operating in lockstep at 500\,MHz. In moving dispatch to the R5, we still need the MAC on the A53 to interpret the same assignment, e.g., to prepare the feedback descriptor. We therefore compile two copies of the OAI routines for determining the DCI size and interpreting the resource allocation, one for each processor. For the R5 we extract 116 functions from OAI v3.0.0 and verify their checksums at build time before linking them with the board firmware. Of the approximately 24,200 lines of firmware, 9,400 are extracted from OAI and 14,800 are specific to the board. Linux loads the 134\,KB image into tightly coupled memory and on-chip RAM via \texttt{remoteproc}.

\subsection{Cortex-A53 Software Integration}\label{sec:software}
To retain the MAC policies and upper layers of OAI on the four Cortex-A53 cores, we replace the radio interface of OAI with a plug-in for the PL. For instance, in receiving a transport block, the plug-in needs access to both the data in ring~A and the registers of the PL. We use \texttt{/dev/mem} to map both into the address space of the plug-in. With the Linux userspace I/O interface, we can receive interrupts in the plug-in without reserving a core for polling.

To integrate the PL and R5 with OAI, we modified 22 files (1,788 insertions and 166 deletions) and added 9,900 lines of interface code within OAI. The job builders and fabric driver, the radio plug-in and the R5 configuration agent account for an additional 15,000, 7,700 and 2,400 lines, respectively.

The dispatch tests and final evaluation used different R5 images with the same bitstream. At startup, \texttt{ue20} verifies all three binaries and the control scripts against the bundle manifest (Appendix~\ref{app:artifact}).

\subsection{Live 5G Testbed}\label{sec:cell}
We evaluate RFSoC-UE on a standalone 5G network with an OAI v3.0.0 gNB and an Open5GS core (Fig.~\ref{fig:test}(a)). The central unit (CU) and distributed unit (DU) share a rack server. The DU communicates with a Benetel RAN650 O-RU over a 7.2x fronthaul. The switch on this path serves as the Precision Time Protocol grandmaster. We place the antennas of the O-RU and the UE inside a Faraday cage (Fig.~\ref{fig:test}(b)). The GPSDO supplies the 10\,MHz reference to RFSoC-UE. We use its 1\,PPS output for diagnostics only.

The n78 cell repeats three downlink slots, one special slot and one uplink slot every 2.5\,ms. The special slot allocates six symbols to downlink, four to the guard interval and four to uplink. We modified the OAI DU (\texttt{00477c80}) to configure the minimum feedback and uplink scheduling delays independently and to withhold user traffic during O-RU blanking at the start of each GPS second.

% ===== tab_area =====
\begin{table}[!t]
\caption{Post-route utilization of the XCZU48DR}
\label{tab:area}
\tblsetup\renewcommand{\arraystretch}{1.04}
\newcommand{\resourcebar}[1]{\tikz[baseline=-.04ex,x=.125mm,y=1mm]{%
  \fill[grid!55] (0,0) rectangle (100,1.65);
  \fill[navy] (0,0) rectangle (#1,1.65);}}
\begin{tabular*}{\columnwidth}{@{\extracolsep{\fill}}lrrrr@{}}
\toprule
\textbf{Resource} & \textbf{Used} & \textbf{Available} & \multicolumn{2}{r}{\textbf{Utilization}} \\
\midrule
Lookup tables (LUTs) & 262,182 & 425,280 & 61.65\% & \resourcebar{61.65}\\
Flip-flops & 336,153 & 850,560 & 39.52\% & \resourcebar{39.52}\\
\band{Occupied CLBs} & 49,224 & 53,160 & \textbf{92.60\%} & \resourcebar{92.60}\\
Block RAMs (36\,Kb) & 521 & 1,080 & 48.24\% & \resourcebar{48.24}\\
UltraRAMs & 61 & 80 & 76.25\% & \resourcebar{76.25}\\
DSP slices & 365 & 4,272 & 8.54\% & \resourcebar{8.54}\\
SD-FEC units & 3 & 8 & 37.50\% & \resourcebar{37.50}\\
\bottomrule
\end{tabular*}
\end{table}

To limit retransmissions, we reduced the first-transmission block error rate (BLER) thresholds for outer-loop link adaptation (OLLA) in both directions from the OAI defaults of 5\% and 15\% to 1\% and 5\%~\cite{oaimac}. Under sustained uplink traffic, the gNB raises the modulation and coding scheme (MCS) index by one below 1\% filtered BLER, lowers it above 5\% and otherwise retains it. We set the gNB target signal-to-noise ratios (SNRs) for PUSCH and PUCCH to 17 and 23\,dB, respectively (defaults 20 and 15\,dB).

\subsection{RF Setup, Baselines, and Workloads}\label{sec:setup}
We activate one UE at a time and compare one spatial layer in each direction. The commercial UE (Motorola moto~g) reports a single uplink layer. We limit its downlink to one layer at the gNB, which still permits receive diversity. The phone occupies a different position in the cage, whereas RFSoC-UE and the X300 share the same antenna pair across trials. At 100\,MHz, the SSB reference signal received power is approximately $-62$\,dBm for RFSoC-UE and $-44$ to $-42$\,dBm for the phone. Under the \pairrate{200}{40} UDP load, the median uplink SNRs across gNB reports were 16.3 and 18.3\,dB, respectively. The phone used closed-loop power control. RFSoC-UE and the X300 used the open-loop PUSCH parameters $P_0$ and $\alpha$ from RRC and the UE's path-loss estimate. In these builds, the gNB's transmit power control commands did not adjust the PUSCH waveform.

All UEs use the 64-QAM uplink table up to MCS 28. On the downlink, RFSoC-UE and the phone use the 256-QAM table and the X300 uses the 64-QAM table. The X300 connects over 10\,GbE to a Ryzen~9 5900XT workstation running OAI nrUE v3.0.0. We use the unmodified release at 40\,MHz and two upstream initial-access fixes at 100\,MHz (Appendix~\ref{app:wiring}).

All UEs use the same \texttt{iperf3} server. RFSoC-UE and the phone run v3.16 clients. We measure TCP throughput separately in each direction and round-trip time (RTT) at idle and during downloads. At 100\,MHz, we offer \pairrate{100}{40} (downlink/uplink) in the 900\,s acceptance test. In the 600\,s concurrent UDP trials, we offer \pairrate{200}{40} to RFSoC-UE and the phone and \pairrate{200}{20} to the X300. All 469 RFSoC-UE rank reports indicate one layer. At 40\,MHz, we offer \pairrate{40}{8} to RFSoC-UE and the X300 for 300\,s.

%% file: sections/06-evaluation.tex
% ===== evaluation =====
\section{Evaluation}
\label{sec:eval}
We evaluate resource utilization, functional correctness and timing on RFSoC-UE and compare its end-to-end performance with that of the phone and OAI nrUE on the X300. Unless otherwise stated, we use the 100\,MHz configuration. We release the cell profiles and analysis scripts with the implementation at \mbox{\url{https://github.com/int-lab/rfsoc-ue-public}}.

\subsection{FPGA Utilization and Timing Closure}

Vivado placed the uplink chain around the SD-FEC encoder and the downlink chain around the two decoders (Fig.~\ref{fig:floor}). The OFDM and sample-timing logic lies along the RF converter bank.

The design occupies 92.60\% of the configurable logic blocks (CLBs), leaving only 3,936 unoccupied (Table~\ref{tab:area}). Although we use 61.65\% of the lookup tables (LUTs), most of the spare LUTs reside in partially occupied CLBs. On-chip memory further limits replication of the PHY. A second PDSCH front end would consume all 19 remaining UltraRAMs, whereas a second copy of both stages would require 27 (Appendix~\ref{app:traces}).

% ===== fig_floor =====
\begin{figure}[!t]
\centering
% Vivado map, preserved verbatim in the PNG. Original image is 1005 by 1731 pixels at 300 dpi.
% Viewport x=52..974, y=26..1390 from top. A quarter turn puts the converters at the top.
\input{figures/fig07-floorplan.tex}
\caption{Vivado placement of \texttt{ue\_20bc}. Colors indicate the dominant function per tile. Percentages give the share of all 425,280 device LUTs.}
\label{fig:floor}
\end{figure}

All 971,186 endpoints met timing for speed grade $-2$. The least slack was $+0.017$\,ns on the 300\,MHz DDR4 controller clock and $+0.050$\,ns on the 245.76\,MHz downlink clock. Timing closure accounted for 2\,h 21\,min of the 4\,h 14\,min incremental build on a 16-core Ryzen~9 5900XT.

\subsection{Functional Verification}

% ===== tab_unit =====
\begin{table}[!b]
\caption{Component tests against OAI before integration}
\label{tab:unit}
\tblsetup\renewcommand{\arraystretch}{1.0}
\begin{tabular*}{\columnwidth}{@{\extracolsep{\fill}}llr@{}}
\toprule
\textbf{Function} & \textbf{Test cases} & \textbf{Mismatches}\\
\midrule
PDSCH front end & 206 jobs (6 rejection tests) & 0\\
HARQ soft buffers & 2,275 code blocks & 0\\
PDCCH & 89 jobs, 399 decodes & 0\\
Polar decoder & 385,000,560 cases, 35 sizes & 0\\
PUSCH generator & 38 jobs, 1,085,440 REs & 0\\
PUCCH, PRACH, SRS & 70, 11, 8 cases & 0\\
HARQ bit insertion & 96,839 checks & 0\\
CSI & 152 PL and 160 CPU cases & 0\\
MAC packing & 900,000 grants, 6,000 PDUs & 0\\
Power headroom & 30,744 cases & \textbf{80}\\
\bottomrule
\end{tabular*}
\tabnote{All six PDSCH rejection tests passed. All 80 power headroom discrepancies occurred with path-loss factor $\alpha<1$. RE denotes a resource element.}
\end{table}

% ===== tab_times =====
\begin{table*}[!t]
\caption{Processing intervals on RFSoC-UE at 100\,MHz. All times are in $\mu$s except the last row.}
\label{tab:times}
\tblsetup\renewcommand{\arraystretch}{.96}
\begin{tabular*}{\textwidth}{@{\extracolsep{\fill}}llrrrr@{}}
\toprule
\textbf{Operation} & \textbf{Start $\rightarrow$ end} & \textbf{p50} & \textbf{p99} & \textbf{p99.9} & \textbf{Max.}\\
\midrule
\multicolumn{6}{@{}l}{\band{Downlink dispatch}}\\
Grant at R5 & CORESET end $\rightarrow$ grant at R5 & 104 & 112 & 124 & 637\\
Grant at A53 & CORESET end $\rightarrow$ grant at A53 & 124 & 192 & 349 & 884\\
R5 processing & DCI at R5 $\rightarrow$ PDSCH job ready & 54 & 62 & 64 & 70\\
PDSCH admission & Slot start $\rightarrow$ job received by PL & 192 & 204 & 208 & 229\\
\midrule
\multicolumn{6}{@{}l}{\band{HARQ feedback}}\\
PDSCH decoding & Last PDSCH symbol $\rightarrow$ CRC at A53 & 286 & 467 & 572 & 1,137\\
PDSCH, $\geq 30$ code blocks & Last PDSCH symbol $\rightarrow$ CRC at A53 & 573 & 670 & 823 & 1,671\\
PUCCH descriptor & PDSCH slot start $\rightarrow$ ready on A53 & 326 & 889 & 1,191 & 2,026\\
\midrule
\multicolumn{6}{@{}l}{\band{Uplink data preparation}}\\
PUSCH, $<100$ bytes & Grant timestamp $\rightarrow$ PL job issue & 103.7 & 104.3 & --- & 104.3\\
PUSCH, 8,000--15,999 bytes & Grant timestamp $\rightarrow$ PL job issue & 120.2 & 126.2 & --- & 126.8\\
PUSCH, $\geq16{,}000$ bytes & Grant timestamp $\rightarrow$ PL job issue & 131.6 & 134.6 & 135.0 & 135.2\\
\multicolumn{6}{@{}l}{\makebox[0pt][l]{\emph{Estimated interval from the grant timestamp to PUSCH readiness}\quad 718\,$\mu$s (median, $<100$ bytes) and 750\,$\mu$s (p99.9, $\geq16{,}000$ bytes).}}\\
\midrule
\multicolumn{6}{@{}l}{\band{Data delivery}}\\
DMA ring A & PL write $\rightarrow$ A53 handler entry & 120 & 200 & 340 & 1,576\\
Downlink & Last symbol $\rightarrow$ application delivery & 735 & 2,787 & --- & 2,889\\
Downlink & CRC at A53 $\rightarrow$ application delivery & 380 & 2,389 & --- & 2,544\\
Uplink \textbf{(ms)} & Application submission $\rightarrow$ transmission & 16.1 & 19.0 & --- & 20.4\\
\bottomrule
\end{tabular*}
\tabnote{Unless otherwise indicated, measurements are from the 900\,s acceptance run with concurrent UDP traffic at \rate{100} downlink and \rate{40} uplink. The PDSCH row for 30 or more code blocks uses Mixed~2, a ping and bidirectional TCP run that ended in uplink overload. Dedicated PUSCH probes timed job issue for 74 blocks below 100 bytes and 1,213 blocks of at least 16,000 bytes. For PUSCH, the probe records the interval from the grant timestamp to job issue in the PL. We add a configured allowance of $614.7\us$ for subsequent processing to estimate readiness. Application delivery and submission intervals come from idle ping probes. The A53 clock may understate intervals by up to approximately $20\us$. Dashes denote unreported statistics.}
\end{table*}

In verifying the functions offloaded to the PL and R5, we first check the individual blocks against OAI. We then repeat the comparison on a live cell, where the inputs to a block depend on the outcome of processing preceding slots (Section~\ref{sec:verify}).

\textbf{Component tests.}
Table~\ref{tab:unit} reports the component tests that compared discrete outputs against OAI. In assembling a MAC PDU, for instance, we checked the packing decisions on 900,000 grants and the contents of 6,000 PDUs. The only discrepancies in the table concern the power headroom report. For 80 of 30,744 inputs, the implementations differed by one quantization step. All 80 cases had a path-loss compensation factor $\alpha<1$. For the FFT, the error vector magnitude did not exceed $-46.9$\,dB in 34 runs. In 200 LDPC tests, the C model of the SD-FEC decoder decoded every block that OAI decoded successfully.

\textbf{Shadow execution.}
During integration, we ran OAI on a workstation and compared its outputs with those of successive bitstreams. On the downlink, we obtained identical results for 183,799 transport blocks and 5,044 CSI measurements. On the uplink, we compared the checksums of 3,246,247 symbols and the results for 1,083,264 grants without observing a discrepancy. We subsequently matched 176,928 uplink blocks assembled in the PL. With the final bitstream and an earlier R5 image, we obtained identical dispatch decisions for 132,488 downlink data jobs and 263,978 control jobs.

\textbf{Board-only acceptance.}
In the 900\,s acceptance test of \texttt{ue-2.0-final}, we ran OAI on the A53 and compared its results with those of the PL. Of 628,691 grants, two arrived late shortly after attachment and were rejected. We obtained identical results on the remaining 628,689 grants, of which 618,055 were for initial transmissions and 10,634 for retransmissions. We also checked 5,998 of the 47,970 CSI measurements and found no discrepancy. While we also check the contents of assembled MAC PDUs during integration, we cannot infer the number of bytewise comparisons in the acceptance run from the number of grants.

\subsection{Processing Latency and Timing Margins}
\label{sec:timing}
We compare the processing times for downlink reception, HARQ feedback and uplink transmission with the deadlines imposed by the serving cell.

\textbf{Timing setting.}
The gNB constrains two slot offsets, $K_1$ from the PDSCH to HARQ feedback and $K_2$ from an uplink grant to the PUSCH. For RFSoC-UE and the phone, these minima were four and two slots, respectively. With the symbol allocations used for RFSoC-UE, this left $1{,}951\us$ from the last PDSCH symbol to the PUCCH and $951\us$ from the end of the CORESET carrying the grant to the scheduled start of the first PUSCH symbol. For the X300, the gNB set both the minimum $K_1$ and \texttt{min\_rxtxtime} to six slots, with the eight values of $K_1$ extending through slot offset 13. The X300 host used \texttt{ue-capability-rx2tx} values of five slots at 40\,MHz and six at 100\,MHz.

\textbf{Downlink dispatch.}
The first deadline in receiving a transport block is imposed by the lifetime of the resource grid in the PL (Fig.~\ref{fig:timeline}). The R5 has until $1{,}300\us$ from the beginning of the slot to submit the PDSCH job. In the acceptance run, the jobs reached the PL $192\us$ after slot start at the median and $208\us$ at the 99.9th percentile (p99.9). Even the latest job, at $229\us$, arrived $1{,}071\us$ before the deadline (Table~\ref{tab:times}).

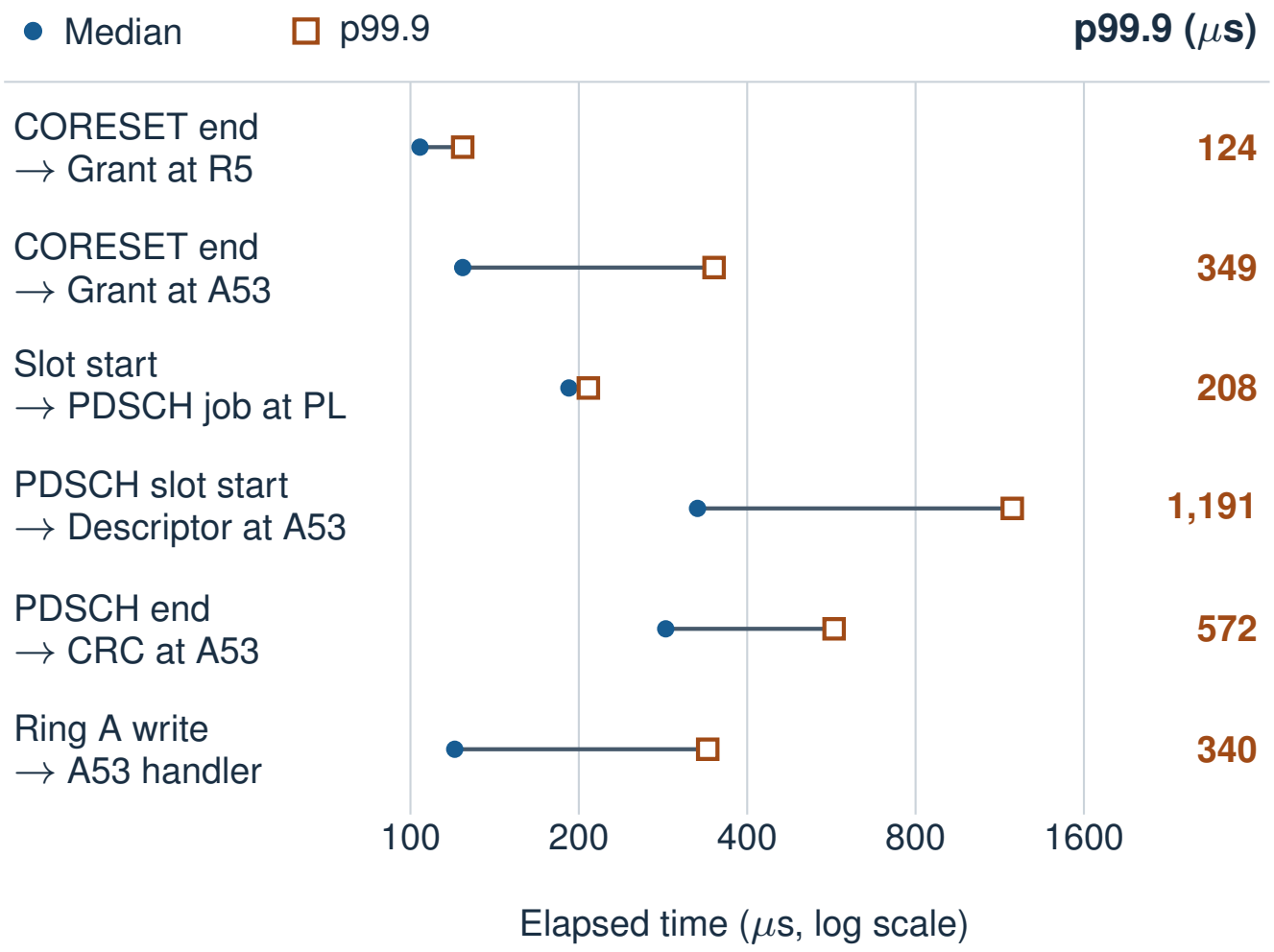
\begin{figure}[!t]
\centering
\input{figures/fig08-processing-latency.tex}
\caption{Median and 99.9th percentile during acceptance. The rows show overlapping operations with different time origins. The A53 prepares the PUCCH descriptor while the PL decodes the PDSCH.}
\label{fig:latency}
\end{figure}

An advantage of dispatching directly from the R5 is that we can start decoding without waiting for Linux to receive the assignment. Measured from the end of the CORESET, the grant reached the R5 in $124\us$ and the A53 in $349\us$ at p99.9 (Fig.~\ref{fig:latency}). The grant statistics include grants for which the R5 issues no PDSCH job. We therefore cannot pair the latest grant arrival at the R5 ($637\us$ after the CORESET) with the latest PDSCH job.

% ===== fig_latency =====

\textbf{HARQ feedback.}
For an acknowledgment, the PL needs both the outcome of decoding the transport block and a PUCCH descriptor from the A53. Since OAI can prepare the descriptor while the PL is still receiving the block, we measure the two intervals separately. On the decoding path, we use the time $t_{\rm CRC}$ at which the A53 observes the CRC result as a proxy for completion in the PL. The PL has already produced the result when the A53 observes it, although clock alignment can understate the measured interval (Table~\ref{tab:times}). The PL fixes the acknowledgment bit $200\us$ before the PUCCH symbol. With $t_{\rm end}$ denoting the end of the last scheduled PDSCH symbol, we therefore budget
\begin{equation}
 B_{\rm DL}=Q_{0.999}(t_{\rm CRC}-t_{\rm end})+200\us ,
 \label{eq:dl}
\end{equation}
where $Q_p$ is the empirical quantile at probability $p$. In the acceptance run, the p99.9 budget was $572+200=772\us$, leaving $1{,}179\us$ of the available interval. The smallest recorded margin across individual HARQ decisions was $735\us$. For transport blocks comprising at least 30 code blocks, the corresponding budget was $823+200=1{,}023\us$ in Mixed~2. That distribution includes the uplink overload at the end of the run.

On the descriptor path, we timestamp completion on the A53 relative to the start of the PDSCH slot. At the median and p99.9, OAI had the descriptor ready after $326$ and $1{,}191\us$, respectively. The maximum of $2{,}026\us$ includes the portion of the slot preceding the end of the PDSCH and excludes transfer to the PL. Comparing this maximum directly with $1{,}951\us$ cannot establish whether the descriptor reached the PL on time.

\textbf{Uplink data.}
With the payload staged in the PL before the grant (Section~\ref{sec:uplink}), the median interval from the grant timestamp to PUSCH job issue was $103.7\us$ for blocks below 100 bytes and $131.6\us$ for blocks of at least 16,000 bytes. For the latter, p99.9 was $135.0\us$. Adding the configured processing allowance of $614.7\us$ gives estimated readiness intervals of $718\us$ at the median for small blocks and $750\us$ at p99.9 for large blocks. The $951\us$ scheduling interval begins at CORESET end. Any delay from CORESET end to the recorded grant timestamp must therefore be included when computing the processing margin. We could not determine this offset from the probe records or independently timestamp the first transmitted sample.

\textbf{NR processing times.}
The time available to RFSoC-UE depends on the scheduling offsets of the serving cell. At 30\,kHz subcarrier spacing and with the additional PDSCH DM-RS position set to \texttt{pos1}, the Capability~1 base processing times in TS~38.214 are $N_1=13$ symbols ($463.8\us$) for the PDSCH and $N_2=12$ symbols ($428.1\us$) for the PUSCH~\cite{timing}. The adjustment $d_{2,1}$ is zero if the first PUSCH symbol carries only DM-RS and one otherwise~\cite[clause 6.4]{timing}. The p99.9 downlink budget and the estimated p99.9 uplink processing time exceed the respective Capability~1 base times. The downlink budget fits within the configured feedback interval. The uplink estimate alone does not establish the margin before PUSCH transmission. These measurements do not establish Capability~1 conformance.

\subsection{Real-Time Performance and Scheduling}
\label{sec:realtime}
We examine how often RFSoC-UE misses a deadline under sustained traffic and how interprocessor communication and CPU scheduling affect slot processing.

\textbf{Deadline misses.}
In the 15-minute acceptance run at \pairrate{100}{40}, all 589,708 local HARQ decisions met their deadlines. The transmitter recorded no late arrivals among 767,492 uplink transmit jobs across all signal types. However, five of 722,441 PUCCH descriptors were late. Separate counters recorded 12 missed transmit deadlines after PL activation and two missing acknowledgments at the gNB. We cannot associate either missing acknowledgment with an individual late descriptor or missed transmission in the UE logs. In the 600\,s run at \pairrate{200}{40}, 17 of 477,072 descriptors were late and we recorded 33 missed transmit deadlines.

\textbf{Communication between processors.}
We measured the variability of dispatch separately from that of delivery to Linux. In a firmware test over 114,387 slots, the R5 strobe deviated from the PL slot tick by $-48$ to $+16$\,ns in 99.8\% of slots, with a maximum absolute deviation of 444\,ns. In acceptance, the p99.9 interval from a PL write on ring~A to entry into the A53 handler was $340\us$. Over the 993.2\,s for which ring~A was active, the A53 received 16,223,035 frames without a sequence gap. This count includes the transfer of raw I/Q samples during cell search. Restricting the counters to the 900.24\,s of traffic gives 13,683,995 frames to the A53 and 1,858,963 in the reverse direction, or 15,200 and 2,065 frames/s, respectively. All 42,221 drops on ring~R preceded attachment of the R5. The p99.9 mailbox delays were $2.6\us$ from the A53 to the R5 and $0.6\us$ from the R5 to the A53.

\textbf{Host processing.}
For the X300, we measured the time spent in the corresponding OAI routines on the host at 100\,MHz. The mean and maximum times per call were $194/491\us$ for PDSCH decoding including LDPC (1,308,248 calls), $72/825\us$ for PUSCH encoding (257,774 calls) and $115/1{,}296\us$ for the transmit slot thread (736,891 calls). These counters provide no percentiles. In particular, timing the decoder alone omits the transfer and notification delays included in our measurement from the last PDSCH symbol to CRC observation on the A53.

% ===== tab_ablation =====
\begin{table}[!t]
\caption{Effects of A53 scheduling and overload controls}
\label{tab:ablate}
\tblsetup
\begin{tabularx}{\columnwidth}{@{}>{\tleft}p{.24\columnwidth}>{\tleft}Xrr@{}}
\toprule
\textbf{Mechanism} & \textbf{Metric and workload} & \textbf{Before} & \textbf{After}\\
\midrule
Kernel affinity & Max. wake-up delay ($\mu$s) during SD writes & 23,961 & 30\\
Priority inheritance & Stalls $>0.9$\,ms per minute during TCP upload (recorder on) & 86.5 & 1.9\\
PDCP guard & Disconnects / trials in 20\,s bursts at \rate{200/20} & 2/2 & 0/3\\
\bottomrule
\end{tabularx}
\end{table}

% ===== fig_tcp =====
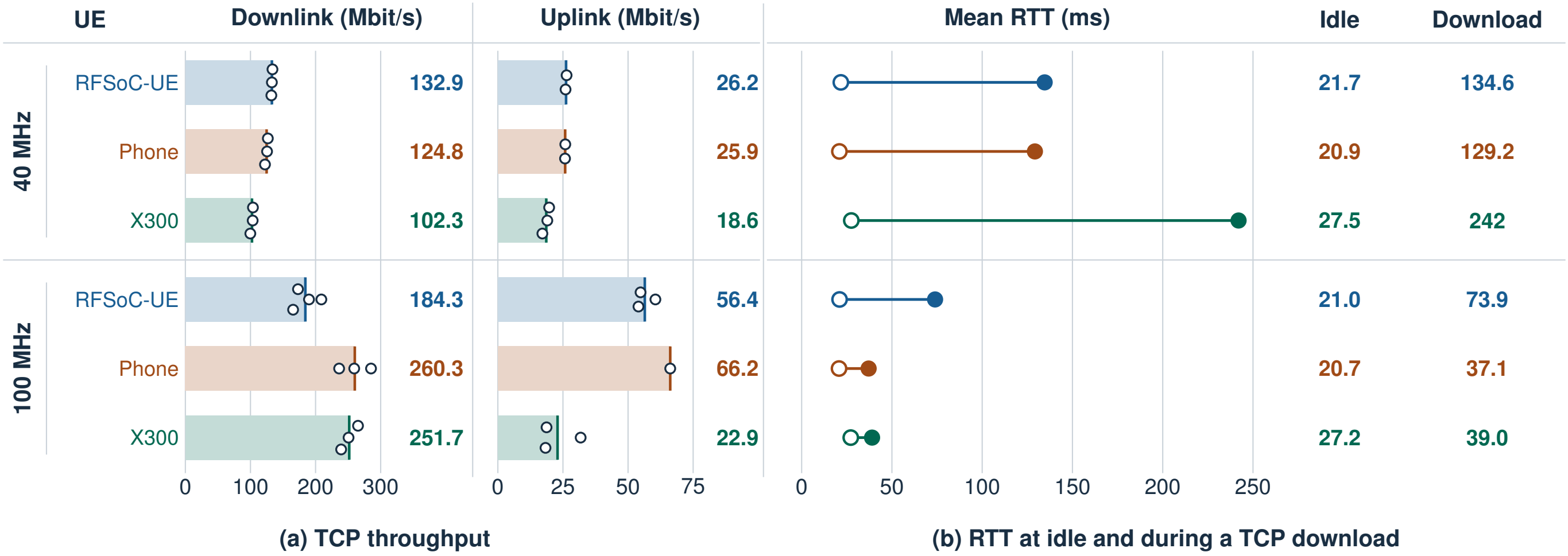
\begin{figure*}[!t]
\centering
\input{figures/fig09-tcp-and-rtt.tex}
\caption{Single-layer TCP transfers and round-trip delay.
(a) Bars give the means of separate downloads and uploads. Each circle marks one trial, including the single phone upload at 100\,MHz.
(b) Open and filled circles give the mean RTT of replies at idle and during a download, respectively. At 40\,MHz we sent 50 idle probes per UE and received all 30 replies per UE under load. At 100\,MHz we sent 260, 100 and 50 idle probes in row order and 100 per UE under load.}
\label{fig:tcp}
\end{figure*}

\textbf{A53 scheduling.}
To examine the sensitivity of slot processing to other work on the A53, we varied the scheduling of kernel work and the handling of contention for OAI locks (Table~\ref{tab:ablate}). With synthetic SD-card writes and no UE traffic, confining kernel work to cores 0 and 1 reduced the maximum wake-up delay of a real-time thread from $23{,}961$ to $30\us$. With the recorder enabled during a TCP upload, priority inheritance reduced the number of slot-thread stalls exceeding 0.9\,ms from 86.5 to 1.9 per minute. We saw no comparable improvement with constant-rate UDP at \pairrate{100}{20}. For 20\,s bursts at \pairrate{200}{20}, the UE disconnected in both trials without the PDCP guard and completed all three trials with it enabled.

\subsection{End-to-End Network Performance}
\label{sec:baselines}
We examine how the throughput and delay experienced by an application on the A53 vary with the bandwidth of the serving cell. We use the same bitstream, R5 firmware and UE executable at 40 and 100\,MHz (Appendix~\ref{app:settings}). In a separate test of cell acquisition, we started the search at 100\,MHz, detected the 40\,MHz cell and reached \texttt{READY} in 185\,s. We measure TCP throughput separately in each direction and use concurrent UDP flows to compare the UEs under the offered loads in Section~\ref{sec:setup}.

\textbf{TCP throughput.}
At 40\,MHz, RFSoC-UE and the phone sustained comparable single-layer TCP rates (Fig.~\ref{fig:tcp}(a)). The mean downlink rates were \rate{132.9} and \rate{124.8} across three trials each, and the mean uplink rates were \rate{26.2} and \rate{25.9} across two trials each. The X300 averaged \rate{102.3} downlink and \rate{18.6} uplink (Appendix~\ref{app:traces}).

At 100\,MHz, the uplink throughput of RFSoC-UE more than doubled to \rate{56.4}, or 2.46 times that of the X300 and 85\% of the single phone upload. On the downlink, RFSoC-UE averaged \rate{184.3}, or 71\% of the phone's \rate{260.3}. The X300 averaged \rate{251.7}. The phone retained receive diversity and received approximately 19\,dB more power than RFSoC-UE (Section~\ref{sec:setup}).

\textbf{Downlink processing on RFSoC-UE.}
To understand why a 2.5-fold increase in bandwidth yielded only a 1.39-fold increase in downlink throughput, we examined the individual TCP transfers at 100\,MHz. From the fourth second of each download, the fraction of one-second intervals in which the rate was between 100 and 150\,Mbit/s varied from 22\% to 59\% across the four trials. For the first of the four downloads reported in Appendix~\ref{app:traces}, we were able to align the application measurements with the transport blocks scheduled by the gNB. In the 15 reporting intervals of 1.28\,s throughout which the rate exceeded 200\,Mbit/s, the gNB scheduled an average of 1,614 new downlink transport blocks. The corresponding counts in the three intervals below 150\,Mbit/s were 940, 966 and 944, all at MCS 27 with no downlink HARQ retransmissions.

To determine whether the uplink constrained the return of TCP acknowledgments, we first examined the uplink rate reported by the gNB. In computing this rate, OAI includes the padding of the scheduled PUSCH transport blocks as well as the resources allocated to retransmissions. We therefore examined the packets traversing the tunnel interface in the two downloads for which we had collected per-thread profiles (Section~\ref{sec:cpu}). In either range of downlink throughput, the UE returned approximately one TCP acknowledgment for every three data packets. While the counts give no indication of a change in the acknowledgment ratio, they do not resolve the delay incurred by individual acknowledgments.

% ===== tab_compare =====
\begin{table}[!t]
\caption{Concurrent downlink and uplink UDP traffic at 100\,MHz}
\label{tab:service}
\tblsetup
\begin{tabular*}{\columnwidth}{@{\extracolsep{\fill}}lrrr@{}}
\toprule
\textbf{Measurement} & \textbf{RFSoC-UE} & \textbf{Phone} & \textbf{X300}\\
\midrule
\multicolumn{4}{@{}l}{\band{Downlink}}\\
Offered rate (Mbit/s) & 200 & 200 & 200\\
First-transmission BLER (\%) & 0.0205 & 2.005 & 0.0090\\
Unrecovered blocks & 0 & 0 & 0\\
Receive socket buffer & 4\,MiB & 224\,KiB & 208\,KiB\\
Datagram loss at \texttt{iperf3} (\%) & 0.030 & 11.08 & 0\\
Mean goodput (Mbit/s) & 199.94 & 177.84 & 200.00\\
\multicolumn{4}{@{}l}{Seconds below 180\,Mbit/s by}\\
\quad Bytes read & 33 & 381 & 15\\
\quad Sequence advance & 32 & 1 & 15\\
\midrule
\multicolumn{4}{@{}l}{\band{Uplink}}\\
Offered rate (Mbit/s) & 40 & 40 & \textbf{20}\\
First-transmission BLER (\%) & 1.862 & 2.388 & 2.036\\
Unrecovered blocks & 26 & 0 & 0\\
Packet loss at server (\%) & 0.0074 & 0.0005 & 0\\
\bottomrule
\end{tabular*}
\tabnote{The gNB reports BLER and unrecovered blocks. Each downlink transfer lasted 600\,s. Application goodput counts the bytes read by \texttt{iperf3}. Sequence progression includes gaps. The socket buffers differed across receivers, precluding attribution of their loss rates to the radio implementation alone. Uplink losses are recorded at the server.}
\end{table}

\textbf{Round-trip time.}
At 100\,MHz, the mean idle RTT was 21.0\,ms for RFSoC-UE and 20.7\,ms for the phone (Fig.~\ref{fig:tcp}(b)). The RFSoC-UE idle probe sent 260 requests at 0.2\,s intervals, whereas the phone sent 100 at 1\,s intervals. For the same RFSoC-UE probes (Table~\ref{tab:times}), the median downlink interval from the last PDSCH symbol to application delivery was $735\us$. The median uplink interval from submission to transmission was 16.1\,ms, including the wait for a grant.

The X300's mean idle RTT exceeded that of RFSoC-UE by 5.8\,ms at 40\,MHz and 6.2\,ms at 100\,MHz. The longer scheduling offsets (Section~\ref{sec:timing}) may account for part of this difference. We did not vary them independently of the UE.

During a TCP download at 40\,MHz, RFSoC-UE averaged 134.6\,ms, close to the 129.2\,ms of the phone and 44\% below the 242\,ms of the X300. At 100\,MHz we measured 73.9\,ms, nearly twice the RTT of either baseline under load. Of 100 probes per UE, three went unanswered on RFSoC-UE and one on the X300.

% ===== fig_jitter =====
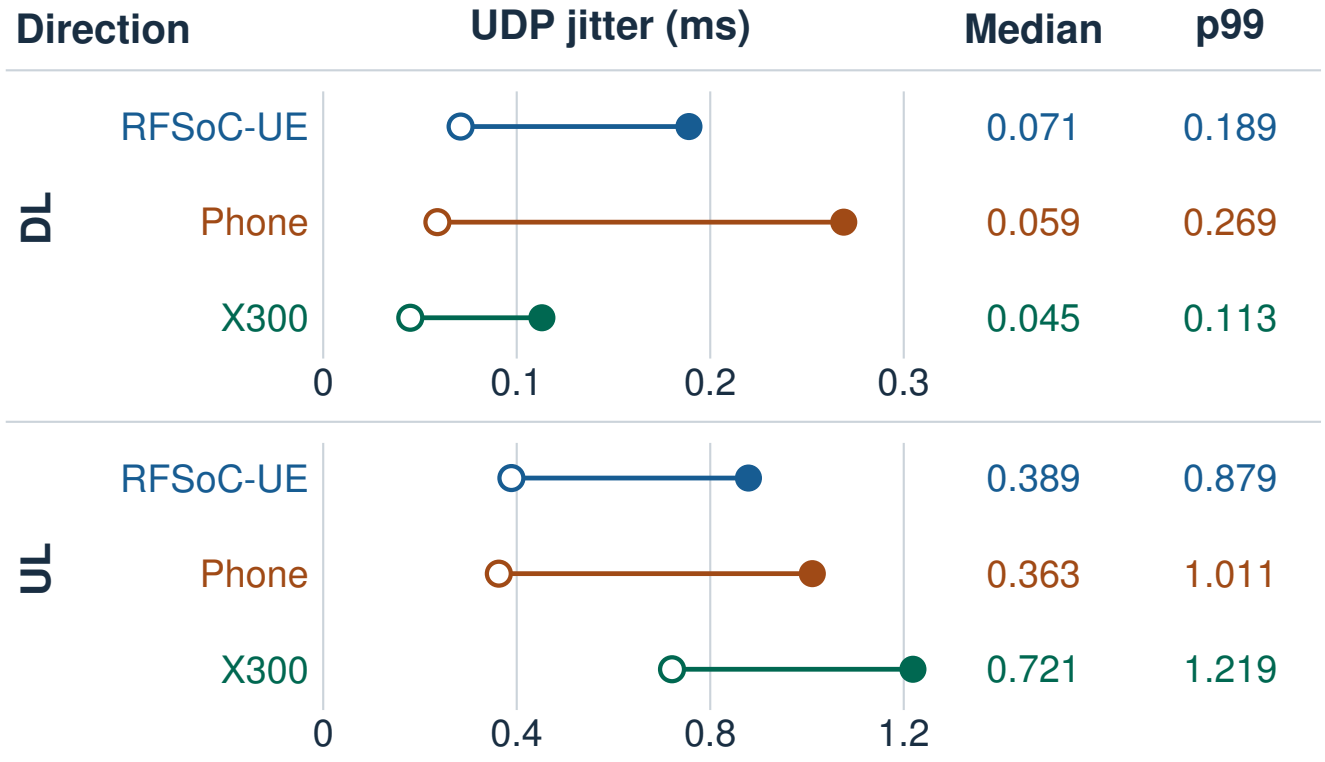
\begin{figure}[!t]
\centering
\input{figures/fig10-jitter.tex}
\caption{Median (open) and 99th percentile (filled) of 600 one-second snapshots of the running \texttt{iperf3} jitter estimate at the receiving application, one run per UE. All downlinks carried an offered load of 200\,Mbit/s. The X300 uplink was offered 20\,Mbit/s, compared with 40\,Mbit/s for RFSoC-UE and the phone. The axes differ in scale.}
\label{fig:jitter}
\end{figure}

\textbf{Concurrent UDP traffic.}
At 40\,MHz we received all 1,250,034 downlink and 250,000 uplink datagrams on the RFSoC-UE link in 300\,s at \pairrate{40}{8}. The X300 also completed this test without loss. Of 119 unrecovered uplink blocks in the RFSoC-UE session, which included TCP, five occurred in the 126,350 blocks of this UDP test. We cannot identify their payloads.

At 100\,MHz, RFSoC-UE remained connected for 15 minutes at \pairrate{100}{40} without a sample slip and delivered all 3,749,997 uplink datagrams. In this 900\,s acceptance run, the downlink receive-buffer overflow counter increased by 92,195, matching the number of datagrams lost by \texttt{iperf3}. With the uplink load held at \rate{40}, RFSoC-UE remained connected in all five runs of 60--600\,s at \rate{200} downlink. Table~\ref{tab:service} compares the three UEs over 600\,s at \rate{200} downlink. We reduced the X300 uplink load to \rate{20} for the reasons discussed below.

\textbf{Delivery to the application.}
Although the gNB recorded no unrecovered downlink transport blocks for any of the three UEs (Table~\ref{tab:service}), the rate at which \texttt{iperf3} retrieved datagrams from the receiving socket differed considerably between RFSoC-UE and the phone. With 200\,Mbit/s offered to each UE, the respective mean goodputs were 199.94 and 177.84\,Mbit/s. On RFSoC-UE, the increase in the receive-buffer overflow counter accounted for all 3,771 missing datagrams. On the phone, the corresponding increase of 1,384,875 closely matched the 1,384,558 losses reported by \texttt{iperf3}. The receive buffers differed in size, however, with 4\,MiB on RFSoC-UE, 224\,KiB on the phone and 208\,KiB on the X300.

On the uplink, most of the loss on RFSoC-UE occurred within a single second. Of approximately 2.5 million datagrams, 186 (0.0074\%) were missing at the server, 148 in that second and the remainder in three other seconds. We also observed 26 unrecovered uplink transport blocks at the gNB, with 12 in one report. We cannot map those blocks to individual datagrams. For the phone, all 13 losses (0.0005\%) occurred in one second.

The distinction between sequence numbers and bytes read is particularly consequential for the phone. Counting the advance in the highest datagram sequence number, which includes gaps, gives only one of 600 one-second intervals below 180\,Mbit/s on the phone and 32 on RFSoC-UE. Counting the bytes delivered to \texttt{iperf3} gives 381 and 33 intervals, respectively. For the X300, both counts were 15.

For each direction, Fig.~\ref{fig:jitter} gives the median and 99th percentile of the running jitter estimate sampled once per second at the receiving application. RFSoC-UE exhibited a higher median than the phone in both directions, whereas the corresponding 99th percentiles were lower on RFSoC-UE (0.189 versus 0.269\,ms downlink and 0.879 versus 1.011\,ms uplink). Each distribution is derived from a single run and depends on when the receiving process reads the datagrams that its socket retains.

\textbf{Downlink scheduling.}
At the same offered load, the gNB scheduled 10.2\% more initial downlink transmissions to RFSoC-UE than to the phone. Of 937,406 such transmissions, 192 failed (0.0205\%), compared with 17,051 of 850,511 (2.005\%) for the phone. To interpret these error rates, we examined the MCS that the gNB selected for each UE. Its median was 19 for RFSoC-UE and 23 for the phone. The BLERs characterize different operating points of the link adaptation algorithm~\cite{oaimac} and cannot be used to rank the receivers by sensitivity.

In the UDP experiment the gNB used MCS 27 for RFSoC-UE in only 22\% of the reports. In each of the 13 reports out of 469 in which the channel quality indicator (CQI) fell to 0--8, the MCS fell to 9--13. In the TCP download discussed above, we observed a reduction in the number of scheduled blocks at a fixed MCS of 27.

\textbf{Uplink throughput of the X300.}
For the X300, increasing the bandwidth from 40 to 100\,MHz raised the mean TCP uplink rate by only \rate{4.3}, from \rate{18.6} to \rate{22.9}. We measured an uplink SNR of 18.6\,dB at 40\,MHz and 18.5\,dB at 100\,MHz. At 100\,MHz the gNB allocated 261 PRBs to the X300 and scheduled approximately 386 transport blocks per second, equivalent to 96\% of the full uplink slots. A separate test in which we increased the received power by 12\,dB yielded only \rate{23.6}. Yet the X300 typically operated at MCS 9, compared with 22--23 at 40\,MHz.

Recall that for the gNB to increment the MCS, the filtered BLER must fall below 1\% (Section~\ref{sec:cell}). At 40\,MHz we counted 260 such reports out of 287 under light load. At 100\,MHz the first-transmission BLER was already 2.5--2.7\% under light load and remained at 2.0--2.4\% under full load. Even at MCS 9 we observed about the same error rate as at MCS 16. Consequently, the gNB seldom had an opportunity to raise the MCS following an idle interval.

The concurrent UDP tests show the effect of increasing the offered uplink load on the X300. With \rate{200} offered on the downlink, the server recorded 21\% uplink packet loss at \rate{30}. We therefore limited the X300 uplink load to \rate{20} in Table~\ref{tab:service}. Of 215,319 uplink blocks, 4,384 (2.036\%) required retransmission. All were recovered and the server recorded no uplink datagram loss. In a separate 30\,s test with the uplink alone, we received \rate{38.5} of the \rate{60} offered. The rate sustained with concurrent downlink traffic thus depends on the workload.

% ===== fig_cpu =====
\begin{figure}[!t]
\centering
\input{figures/fig11-cpu-utilization.tex}
\caption{A53 utilization at 100\,MHz. TCP downloads and uploads lasted 60 and 46\,s, respectively. UDP labels give DL/UL loads in Mbit/s for 900 and 600\,s. Profiling during TCP and 100/40 UDP, with additional recording during 100/40, makes these values upper bounds on utilization without instrumentation. The 60\,s TCP downlink profile was collected in a separate run averaging 163.2\,Mbit/s and is excluded from the four single-layer throughput trials in Appendix~\ref{app:traces}.}
\label{fig:cpu}
\end{figure}

\subsection{Processor Utilization and Throughput}\label{sec:cpu}
To assess how much processing capacity remains for applications, we measured the CPU time consumed by the UE threads at 100\,MHz. During a 60\,s TCP download these threads occupied the equivalent of 2.06 of the four A53 cores. How much of the remaining capacity an application can use depends on the work Linux performs on its behalf and on the cores to which we assign the UE threads.

Consider cores 2 and 3, on which we schedule the time-sensitive threads of OAI. During the 60\,s download of Fig.~\ref{fig:cpu}, recorded separately from the four trials in Appendix~\ref{app:traces}, core~2 was idle for 60.9\% of the time, core~3 for just 2.0\%. To make use of the idle time on core~2, we temporarily assign to it the thread that delivers packets from PDCP to the Linux tunnel interface whenever the PDCP queue exceeds 1,000 packets. We restore the original affinity once fewer than 100 packets remain and at least one second has elapsed since the reassignment.

Of the 39 one-second intervals below 150\,Mbit/s after the first three seconds of this download, 37 had core~3 as the last recorded processor of the delivery thread. Over these 39 intervals the thread spent 67\% of the time runnable but waiting to execute. Conversely, in 12 of the 15 intervals above 200\,Mbit/s, the last recorded processor was core~2.

We also measured the load on each core in the two sustained UDP experiments. With \rate{40} on the uplink, doubling the offered downlink rate from \rate{100} to \rate{200} raised the utilization of core~2 from 26.5 to 65.5\%. Core~0, where we also run the traffic applications, was at least 99.9\% busy in both experiments.

For the latter run, the displayed percentages in Fig.~\ref{fig:cpu} sum to approximately 3.43 busy cores (about 86\% utilization, up from 38\% at idle). This figure includes Linux and the applications but excludes the R5 and PL. On the host driving the X300, the 4.31 cores we measured at \pairrate{200}{20} cover the nrUE process alone. We therefore cannot infer the relative cost of processing a packet from the two CPU measurements.

%% file: figures/fig07-floorplan.tex
\begin{tikzpicture}[x=1mm,y=1mm,font=\sffamily\fontsize{7.45}{8.1}\selectfont,
  text=ink, every node/.style={inner sep=0pt,outer sep=0pt}]
\definecolor{fpDown}{RGB}{42,120,214}
\definecolor{fpUp}{RGB}{235,104,52}
\definecolor{fpOfdm}{RGB}{0,131,0}
\definecolor{fpControl}{RGB}{232,123,164}
\definecolor{fpMem}{RGB}{237,161,0}
\definecolor{fpDma}{RGB}{27,175,122}
\definecolor{fpMisc}{RGB}{168,167,160}
\definecolor{fpPs}{RGB}{247,247,244}
\node[anchor=south west] at (0,0) {\rotatebox{90}{\includegraphics[trim=12.48bp 81.84bp 7.44bp 6.24bp,clip,height=52mm]{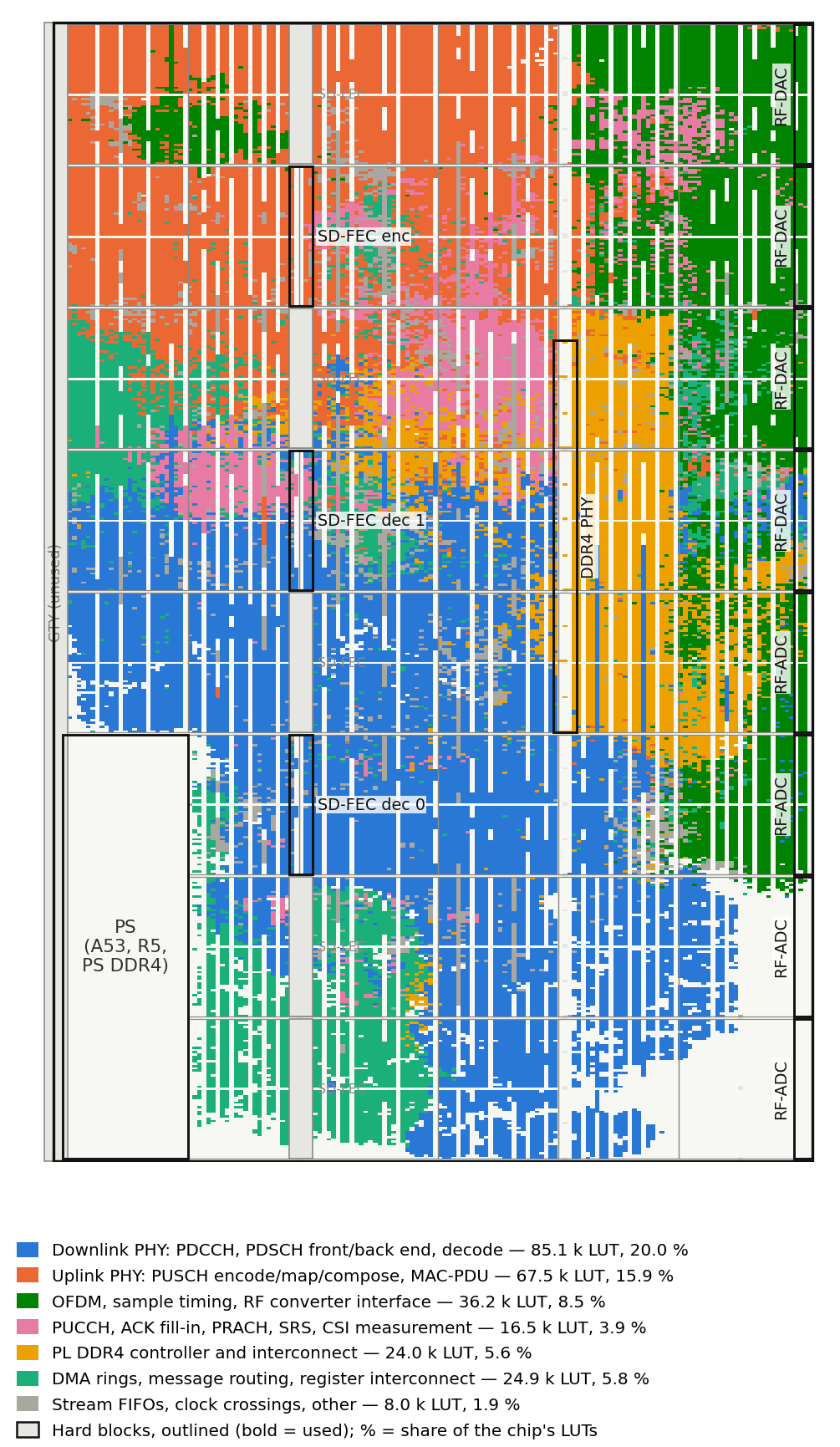}}};
% Typeset hard-block identifiers at column size. Boxes mask only the annotation regions.
\begin{scope}[font=\sffamily\bfseries\fontsize{6.55}{7}\selectfont]
\fill[fpPs] (32.7,1.15) rectangle (51.75,6.5);
\node at (42.2,3.8) {PS};
\fill[fpPs] (0.05,0.02) rectangle (51.94,0.97);
\draw[black!65,line width=.32pt] (.04,.97)--(51.96,.97);
\draw[black!65,line width=.32pt] (0.04,.03) rectangle (51.96,35.13);
\foreach \x in {3.3,16.29,29.25,42.2,48.7}{
 \fill[white] (\x-.34,12.45) rectangle (\x+.34,14.7);}
\foreach \pos/\txt in {9.8/Enc.,22.75/Dec.\,1,35.72/Dec.\,0}{
 \fill[white] (\pos-.48,12.35) rectangle (\pos+.48,17.56);
 \node[fill=white,inner xsep=.36mm,minimum height=2.84mm] at (\pos,13.8) {\txt};}
\node[fill=white,inner xsep=.37mm,minimum height=2.65mm] at (23.5,24.85) {DDR4 PHY};
\fill[white] (.16,32.53) rectangle (51.84,35.00);
\draw[black!65,line width=.32pt] (26,32.53)--(26,35.0);
\node at (13,33.77) {RF-DAC};
\node at (39,33.77) {RF-ADC};
\end{scope}
\node[anchor=west,font=\sffamily\bfseries\fontsize{7.5}{8.1}\selectfont] at (54.1,33.8) {Function};
\node[anchor=east,font=\sffamily\bfseries\fontsize{7.5}{8.1}\selectfont] at (87.6,33.8) {LUTs};
\draw[guide] (54.1,31.6)--(87.6,31.6);
\foreach \cl/\txt/\pct [count=\i from 0] in {
 fpDown/{DL PHY}/20.0,
 fpUp/{UL PHY, MAC}/15.9,
 fpOfdm/{OFDM, RF}/8.5,
 fpControl/{Control, CSI}/3.9,
 fpMem/{PL DDR4}/5.6,
 fpDma/{DMA and regs.}/5.8,
 fpMisc/{FIFOs, other}/1.9}{
 \pgfmathsetmacro{\fy}{29.05-4.52*\i}
 \fill[\cl] (54.1,\fy-1.17) rectangle (56.44,\fy+1.17);
 \node[anchor=west] at (57.8,\fy) {\txt};
 \node[anchor=east] at (87.6,\fy) {\pct\%};}
\end{tikzpicture}%

%% file: figures/fig08-processing-latency.tex
\begin{tikzpicture}[schema]
\fill[navy] (2,54) circle[radius=1.8pt];
\node[anchor=west] at (3.5,54) {Median};
\draw[draw=rust,fill=white,line width=.8pt] (20,53.2) rectangle (21.6,54.8);
\node[anchor=west] at (22.5,54) {p99.9};
\node[anchor=east,font=\dhead] at (87,54) {p99.9 ($\mu$s)};
\draw[guide] (0,50.5)--(87.2,50.5);
\foreach \j/\lab in {0/100,1/200,2/400,3/800,4/1600}{
  \draw[guide] (28+11.6*\j,50.5)--(28+11.6*\j,0)
    node[anchor=north] {\lab};}
\foreach \yy/\startlab/\stoplab/\med/\tailv/\out in {
  46/{CORESET end}/{Grant at R5}/104/124/124,
  37.7/{CORESET end}/{Grant at A53}/124/349/349,
  29.4/{Slot start}/{PDSCH job at PL}/192/208/208,
  21.1/{PDSCH slot start}/{Descriptor at A53}/326/1191/{1,191},
  12.8/{PDSCH end}/{CRC at A53}/286/572/572,
  4.5/{Ring A write}/{A53 handler}/120/340/340}{
  \node[anchor=west,align=left] at (0,\yy) {\startlab\\$\to$~\stoplab};
  \pgfmathsetmacro{\xa}{28+11.6*ln(\med/100)/ln(2)}
  \pgfmathsetmacro{\xc}{28+11.6*ln(\tailv/100)/ln(2)}
  \draw[edge,line width=.8pt] (\xa,\yy)--(\xc,\yy);
  \fill[navy] (\xa,\yy) circle[radius=1.7pt];
  \draw[draw=rust,fill=white,line width=.8pt] (\xc-.67,\yy-.67) rectangle (\xc+.67,\yy+.67);
  \node[anchor=east,font=\dfont\bfseries,text=rust] at (87,\yy) {\out};}
\node at (51,-7.7) {Elapsed time ($\mu$s, log scale)};
\end{tikzpicture}%

%% file: figures/fig09-tcp-and-rtt.tex
\begin{tikzpicture}[schema,y=.91mm]
\node[font=\dhead] at (10,58) {UE};
\node[font=\dhead] at (37.3,58) {Downlink (Mbit/s)};
\node[font=\dhead] at (71.1,58) {Uplink (Mbit/s)};
\draw[guide] (0,55)--(87.2,55);
\draw[guide] (0,27.5)--(87.2,27.5);
\draw[guide] (54.1,0)--(54.1,60.1);
\foreach \j in {0,1,2,3}{
  \pgfmathtruncatemacro{\dlval}{100*\j}
  \pgfmathtruncatemacro{\ulval}{25*\j}
  \draw[guide] (21+7.5*\j,54)--(21+7.5*\j,.5) node[anchor=north] {\dlval};
  \draw[guide] (57+7.5*\j,54)--(57+7.5*\j,.5) node[anchor=north] {\ulval};}
\foreach \yb/\bw in {41.25/40,13.75/100}{
 \node[font=\dhead,rotate=90] at (2.2,\yb) {\bw~MHz};
 \draw[guide] (5,\yb-10.9)--(5,\yb+10.9);}
\foreach \yy/\who/\col/\dm/\um/\dl/\ul in {
  50/{RFSoC-UE}/navy/132.933/26.2/132.9/26.2,
  41.25/{Phone}/rust/124.833/25.85/124.8/25.9,
  32.5/{X300}/teal/102.333/18.6/102.3/18.6,
  22.5/{RFSoC-UE}/navy/184.325/56.433/184.3/56.4,
  13.75/{Phone}/rust/260.267/66.2/260.3/66.2,
  5/{X300}/teal/251.733/22.933/251.7/22.9}{
 \node[anchor=east,text=\col,font=\sffamily\fontsize{7.25}{8.05}\selectfont,inner sep=0pt] at (20.25,\yy) {\who};
 \foreach \start/\scaleval/\mean/\labelx/\val in {21/.075/\dm/53.7/\dl,57/.3/\um/87.7/\ul}{
   \fill[\col!23] (\start,\yy-2.8) rectangle (\start+\mean*\scaleval,\yy+2.8);
   \draw[\col,line width=.85pt] (\start+\mean*\scaleval,\yy-2.8)--(\start+\mean*\scaleval,\yy+2.8);
   \node[anchor=east,font=\dfont\bfseries,text=\col] at (\labelx,\yy) {\val};}}
\foreach \v/\yy/\dy in {132.1/50/-1.65,133.8/50/1.65,132.9/50/0,
122.3/41.25/-1.65,126.7/41.25/1.65,125.5/41.25/0,
99.8/32.5/-1.65,103.4/32.5/0,103.8/32.5/1.65,
208.9/22.5/0,165.5/22.5/-1.3,173/22.5/1.3,189.9/22.5/0,
236.2/13.75/0,259.4/13.75/0,285.2/13.75/0,239.3/5/-1.5,250.7/5/0,265.2/5/1.5}
  \draw[fill=white,draw=ink,line width=.61pt] (21+\v*.075,\yy+\dy) circle[radius=1.62pt];
\foreach \v/\yy/\dy in {26.4/50/.9,26/50/-.9,25.8/41.25/-.9,25.9/41.25/.9,
19.7/32.5/1.65,17.1/32.5/-1.65,19/32.5/0,
54.8/22.5/.9,54/22.5/-.9,60.5/22.5/0,66.2/13.75/0,18.3/5/-1.3,31.8/5/0,18.7/5/1.3}
  \draw[fill=white,draw=ink,line width=.61pt] (57+\v*.3,\yy+\dy) circle[radius=1.62pt];
\draw[guide] (87.6,0)--(87.6,60);
\draw[guide] (88,55)--(180,55);
\draw[guide] (88,27.5)--(180,27.5);
\node[font=\dhead] at (118,58) {Mean RTT (ms)};
\foreach \xx/\who in {154/Idle,171/Download}{
 \node[font=\dhead] at (\xx,58) {\who};}
\foreach \v in {0,50,100,150,200,250}{
 \draw[guide] (92+.208*\v,54)--(92+.208*\v,.5) node[anchor=north] {\v};}
\foreach \yy/\col/\a/\b in {50/navy/21.7/134.6,41.25/rust/20.9/129.2,32.5/teal/27.5/242,22.5/navy/21.0/73.9,13.75/rust/20.7/37.1,5/teal/27.2/39.0}{
 \draw[\col,line width=.9pt] (92+.208*\a,\yy)--(92+.208*\b,\yy);
 \draw[\col,fill=white,line width=.8pt] (92+.208*\a,\yy) circle[radius=2.35pt];
 \fill[\col] (92+.208*\b,\yy) circle[radius=2.65pt];
 \node[font=\dfont\bfseries,text=\col] at (154,\yy) {\a};
 \node[font=\dfont\bfseries,text=\col] at (171,\yy) {\b};}
\node[font=\dhead] at (44,-8) {(a) TCP throughput};
\node[font=\dhead] at (134,-8) {(b) RTT at idle and during a TCP download};
\end{tikzpicture}%

%% file: figures/fig10-jitter.tex
\begin{tikzpicture}[schema,y=0.93mm]
\node[head] at (0,53) {Direction};
\node[font=\dhead] at (40,53) {UDP jitter (ms)};
\node[font=\dhead] at (68,53) {Median};
\node[font=\dhead] at (81,53) {p99};
\draw[guide] (0,50)--(87,50);
\draw[guide] (0,25)--(87,25);
\foreach \top/\xs/\labela/\labelb/\labelc/\bw in {25/128/0.1/0.2/0.3/DL,0/32/0.4/0.8/1.2/UL}{
 \node[rotate=90,font=\dhead] at (2,\top+14.5) {\bw};
 \foreach \x/\val in {0/0,1/\labela,2/\labelb,3/\labelc}{
  \draw[guide] (21+\x*12.8,\top+23.5)--(21+\x*12.8,\top+4.5) node[anchor=north] {\val};}}
\foreach \y/\name/\col/\a/\b/\factor in {
46/RFSoC-UE/navy/0.071/0.189/128,39.2/Phone/rust/0.059/0.269/128,32.4/X300/teal/0.045/0.113/128,
21/RFSoC-UE/navy/0.389/0.879/32,14.2/Phone/rust/0.363/1.011/32,7.4/X300/teal/0.721/1.219/32}{
 \node[anchor=east,text=\col] at (20.7,\y) {\name};
 \draw[\col,line width=.9pt] (21+\factor*\a,\y)--(21+\factor*\b,\y);
 \draw[\col,fill=white,line width=.8pt] (21+\factor*\a,\y) circle[radius=2.25pt];
 \fill[\col] (21+\factor*\b,\y) circle[radius=2.55pt];
 \node[text=\col] at (68,\y) {\a};
 \node[text=\col] at (81,\y) {\b};}
\end{tikzpicture}%

%% file: figures/fig11-cpu-utilization.tex
\begin{tikzpicture}[schema,y=0.91mm]
\node[font=\dhead] at (50,43) {A53 busy time (\%)};
\foreach \x/\name in {23/Core 0,41/Core 1,59/Core 2,77/Core 3}{
 \node[font=\dhead] at (\x,37) {\name};}
\node[head] at (0,37) {Workload};
\draw[guide] (0,34)--(87,34);
\draw[guide] (0,17)--(87,17);
\foreach \y/\name/\col/\a/\b/\c/\d in {
29.5/{TCP DL}/navy/76.7/87.0/39.1/98.0,
21.5/{TCP UL}/navy/65.1/75.6/15.4/85.0,
12.5/{100/40}/teal/100/91.8/26.5/92.7,
4.5/{200/40}/teal/99.9/86.8/65.5/91.0}{
 \node[anchor=west,text=\col] at (0,\y) {\name};
 \foreach \x/\u in {15/\a,33/\b,51/\c,69/\d}{
  \fill[ext] (\x,\y-2.9) rectangle (\x+16,\y-1.8);
  \fill[\col!84] (\x,\y-2.9) rectangle (\x+.16*\u,\y-1.8);
  
  \node[text=ink] at (\x+8,\y+.5) {\u};}}
\end{tikzpicture}%

%% file: sections/07-discussion-and-limitations.tex
% ===== closing =====
\section{Discussion and Limitations}
\label{sec:discussion}
\textbf{Programmability and timing.}
RFSoC-UE fixes the streaming PHY and time-critical MAC operations in the bitstream while retaining control of channel reporting and uplink multiplexing in OAI. OAI can supply the payload and logical-channel priorities before the gNB specifies the transport block size. For a new transmission, the PL can thus assemble a MAC PDU of the granted size within the scheduling interval in Section~\ref{sec:timing} without waiting for Linux to schedule a payload transfer.

The extent to which we can modify the UE at run time depends on the parameters exposed to OAI. Whereas OAI changes a logical-channel priority by updating the packing table, replacing the decoder requires rebuilding the FPGA bitstream. Our incremental build alone took 4\,h 14\,min. Making the decoder iteration limit configurable from OAI would allow the same bitstream to support a study of the tradeoff between decoding latency and error rate.

\textbf{On-board packet processing.}
The IP applications share the four A53 cores with the protocol stack. While RFSoC-UE and the phone achieved comparable TCP downlink rates at 40\,MHz, the mean rate of RFSoC-UE at 100\,MHz was 71\% of that of the phone. Across 13 ten-second intervals in three downloads, the TCP rate correlated with the fraction of each interval for which the PDCP delivery thread was assigned to core~2 ($r=0.94$). The assignment, however, depends on the number of packets awaiting delivery at PDCP. To quantify the contribution of reassignment to throughput, we would need to vary processor affinity independently of this queue occupancy.

Moving the application to an Ethernet client leaves packet forwarding on the A53. In this configuration, RFSoC-UE sustained \pairrate{100}{40} in the downlink and uplink, respectively. We did not test higher forwarding rates. Sharing packet buffers between the cellular and Ethernet interfaces could reduce the processing cost per packet.

\textbf{Spatial multiplexing.}
With one transmit and one receive chain, the present implementation operates on a single spatial layer. The PDSCH front and back ends together occupy 27 UltraRAMs. Direct replication of both stages for a second downlink layer would require another 27, exceeding the 19 remaining on the device (Table~\ref{tab:area} and Appendix~\ref{app:traces}). A multilayer implementation on this device would therefore require less storage per layer, for instance by allowing the layers to share receive buffers.

\textbf{Radio environment.}
We evaluated a stationary link in a single n78 cell using the external 10\,MHz frequency reference required by RFSoC-UE. We enclosed the antennas in a Faraday cage for repeatability, precluding a measurement of uplink range. To evaluate coverage outside the cage, we plan to add an external power amplifier to the transmit path. We did not test the UE with other gNB implementations. Mobility across cells would further require the UE to support handover.

%% file: sections/08-related-work.tex
\section{Related Work}
\label{sec:related}
The UE platforms in Table~\ref{tab:position} differ both in where they execute the PHY and in the extent to which researchers can inspect and modify protocol procedures.

\textbf{Commercial UEs and modem diagnostics.}
The integration of the RF transceiver, baseband modem and protocol stack in a compact device makes commercial UEs attractive for end-to-end evaluation of cellular networks. The modem firmware determines which protocol events the experimenter can observe. Qualcomm provides 5G diagnostics on supported devices through QXDM Professional, available under an annual license~\cite{qxdm}. Among the modem records that MobileInsight~\cite{mobile,mi5g} exposes to applications are NR RRC messages and MAC events pertaining to random access. Although a researcher can reconstruct protocol exchanges from these records, changing the PHY and MAC procedures that produced them generally requires access to the modem implementation. Commercial licenses are available for implementations such as WiSig's NR UE stack~\cite{wisig}, which executes signal processing on FPGA and DSP hardware and delegates PHY control and the upper layers to Arm processors.

\textbf{Software-defined UEs and hardware acceleration.}
Software-defined UEs such as OAI nrUE~\cite{oaifeatures,nrue} and srsUE~\cite{srsue} permit researchers to inspect and modify the source code for baseband processing and the UE protocol stack. In the USRP configurations employing the B210 in AraSDR~\cite{ara} and the X410 in the study by Lin and Klamka~\cite{lin}, a host computer executes the PHY and upper layers and exchanges a continuous stream of I/Q samples with the radio. The computational cost of this partition is particularly evident on embedded hosts. For OAI nrUE running on a Raspberry Pi Compute Module~5 paired with a USRP B205mini-i, Gummesson Atroshi et al.~\cite{nano} identify LDPC decoding as one of the principal processing bottlenecks.

GPU implementations of the PHY differ in both the processing functions offloaded and the endpoint at which they execute. OAI supports GPU offload of the UE LDPC decoder on Jetson AGX Orin and DGX Spark platforms~\cite{oaigpu}. On the network side, the GPU in NVIDIA's Aerial testbed for AI-RAN research executes the gNB PHY~\cite{aerial}. For a UE that offloads only LDPC decoding, the host must still interpret the downlink assignment and dispatch the decoding job in time for HARQ feedback.

% ===== tab_position =====
\begin{table}[!t]
\caption{Processing and experimental access in representative UEs}
\label{tab:position}
\tblsetup\setlength{\tabcolsep}{2.4pt}
\renewcommand{\arraystretch}{1.07}
\begin{tabularx}{\columnwidth}{@{}>{\tleft}p{.295\columnwidth}>{\tleft}p{.28\columnwidth}>{\tleft}X@{}}
\toprule
\textbf{UE configuration} & \textbf{PHY execution} & \textbf{Experimental access}\\
\midrule
Commercial UE~\cite{mi5g} & Device modem & Selected modem logs and protocol events\\
\addlinespace[2pt]
OAI + USRP~\cite{nrue} & Host CPU & UE PHY and protocol stack on the host\\
\addlinespace[2pt]
OAI + GPU~\cite{oaigpu} & Host CPU + GPU & Host stack with LDPC decoding on the GPU\\
\addlinespace[2pt]
\texttt{uhd-rfsoc} with srsUE~\cite{uhd} & Host CPU & Timestamped I/Q via UHD to host srsUE\\
\midrule
\textbf{RFSoC-UE} & PL with R5 dispatch & OAI policies on the A53 and per-block PL records\\
\bottomrule
\end{tabularx}
\end{table}

\textbf{RFSoC-based radios and UE processing.}
The functional partition of an RFSoC radio determines which samples cross its external interface. The wired n28 experiment reported for \texttt{uhd-rfsoc}~\cite[Fig.~8]{uhd} pairs an RFSoC~4$\times$2 with an x86 workstation running srsUE. For a 20\,MHz channel, the two exchange timestamped I/Q samples over 100\,GbE at 122.88\,MS/s. In the O-RAN radio unit implemented by SORU~\cite{soru}, the programmable logic executes the lower PHY. The resulting split~7.2x interface to the distributed unit carries frequency-domain samples over the fronthaul.

In RFSoC-UE, the received resource grid remains on the same RFSoC~4$\times$2 platform used in the \texttt{uhd-rfsoc} experiment. For the slots it handles, the R5 interprets the downlink assignment and dispatches the decoding job directly to the PL. The A53 exchanges transport blocks, logical-channel data and control information with the PL. Both the downlink and uplink processing chains thus operate on the board without streaming I/Q samples to a host, while OAI retains control of channel reporting and uplink multiplexing.

%% file: sections/09-conclusion.tex
\section{Conclusion}
In this paper, we presented RFSoC-UE, an open-source, self-contained 5G NR UE that integrates the radio transceiver, baseband modem, protocol stack, and IP applications on a single RFSoC board. Through hardware--software partitioning across protocol layers, we accommodated the stringent real-time processing requirements of the PHY and MAC while preserving the programmability of the UE protocol stack. Our proposed AI-assisted development pipeline facilitated the incremental implementation, integration, and verification of hardware processing blocks. Through extensive over-the-air experiments in a standalone 5G network, we demonstrated that RFSoC-UE achieves TCP throughput and idle round-trip latency comparable to those of a commercial off-the-shelf 5G smartphone at 40\,MHz. Note that the current implementation of RFSoC-UE is limited to a single spatial layer and relies on an external 10\,MHz reference for clock synchronization. We have released the source code of RFSoC-UE at \mbox{\url{https://github.com/int-lab/rfsoc-ue-public}}.

%% file: sections/acknowledgment.tex
\pdfbookmark[1]{Acknowledgment}{ackroot}
\section*{Acknowledgment}
We used ChatGPT for manuscript drafting and Claude Code as the AI coding agent. This work is supported by the US National Science Foundation under Grant No. 2538305, No. 2333164, and No. 2428427.

%% file: appendix/appendix.tex
% ===== appendix =====
\pdfbookmark[1]{Appendix}{appendixroot}
\section*{Appendix}
\setcounter{subsection}{0}
\renewcommand{\thesubsection}{\Alph{subsection}}
\renewcommand{\thesubsectiondis}{\Alph{subsection}.}
\renewcommand{\theHsubsection}{appendix.\Alph{subsection}}
\makeatletter
\renewcommand{\@seccntformat}[1]{\csname the#1\endcsname.\enspace}
\makeatother
\linespread{.94}\selectfont
\setlength{\intextsep}{7pt plus 1pt minus 1pt}
\setlength{\textfloatsep}{8pt plus 1pt minus 1pt}
\input{appendix/A-build-and-deployment.tex}

\input{appendix/B-rf-connections-and-host.tex}

\input{appendix/C-ue-configuration-and-features.tex}

\input{appendix/D-verification-and-measurements.tex}

%% file: appendix/A-build-and-deployment.tex
\subsection{Build and Deployment Procedure}
\label{app:artifact}
\textbf{Build identification.}
We identify a build by the combination of binaries in its manifest. For example, the earlier dispatch experiments and the final evaluation share the bitstream \texttt{ue\_20bc} but differ in R5 firmware. For \texttt{ue-2.0-final}, \texttt{ue20} verifies the hashes of this bitstream, firmware \texttt{s10j}, OAI executable \texttt{5e78950f} and the control scripts at startup.

\textbf{Compilation.}
With XCZU48DR and SD-FEC support installed, the \texttt{run.sh} script for each core under \texttt{hls/} invokes C simulation, synthesis and RTL verification. Vivado integrates the HLS cores, RTL and vendor IP under placement and timing constraints. We measured 4\,h 14\,min for the incremental build and estimated 6\,h 50\,min for a clean build by summing the stage durations.

After checksum verification of the functions extracted from OAI, the R5 build invokes the Arm bare-metal toolchain to compile and link these functions. We use an AArch64 cross-compiler for the Linux build of the patched OAI UE. We include the extraction lists, testbenches and board services with the DU modifications, cell profiles and scripts used for analysis.

\textbf{Deployment.}
Given the RF setup and subscriber configuration in Appendices~\ref{app:wiring} and~\ref{app:settings}, the operator starts the UE over SSH with \texttt{ue20 start} and initiates traffic upon \texttt{READY}. The record for each trial links the UE manifest and the cell profile for revision \texttt{00477c80} of the modified DU to the corresponding gNB counters, endpoint logs and \texttt{ue20 judge} output.

%% file: appendix/B-rf-connections-and-host.tex
\subsection{RF Connections and Host Configuration}
\label{app:wiring}
\textbf{RFSoC-UE.}
On the RFSoC~4$\times$2, DAC~A feeds the transmit antenna and ADC~A receives the signal from a separate antenna. Both antennas are inside the Faraday cage, whereas the RFSoC board and Benetel RAN650 are outside (Fig.~\ref{fig:test}(b)). The antenna separation and the amount of inline attenuation on the RFSoC paths could not be verified. The Ethernet port on the board provides a path for SSH and packet forwarding independent of the O-RAN fronthaul.

We connect the 10\,MHz output of the GPSDO to J14 as the frequency reference for the RFSoC board. To determine the frame boundary, OAI uses the signal from the serving cell (Fig.~\ref{fig:sync}). The 1\,PPS output of the GPSDO serves only a diagnostic purpose.

\textbf{X300 baseline.}
The GPSDO-equipped X300 uses a CBX-120 daughterboard with the same transmit and receive antennas as RFSoC-UE. We prevent overload with a 26\,dB attenuator and a receive gain of 3\,dB. On the workstation running UHD~4.8.0, the ConnectX-5 interface terminates the 10\,GbE link from the X300.

Of the 16 isolated logical processors on this 16-core host, we used ten for decoding. We ran Ubuntu 24.04.4 with full preemption in Linux \texttt{6.8.0-107}. At 100\,MHz we set the minimum frequency to 4.98\,GHz under the performance governor and disabled C2. The two upstream changes to OAI at this bandwidth (\texttt{e4c7227} and \texttt{92d2e7a}) correct initial access without modifying the data path.

% Appendix table spacing.
\setlength{\intextsep}{6pt plus 1pt minus 1pt}
\setlength{\floatsep}{9pt plus 1pt minus 1pt}
\renewcommand{\tblsetup}{\centering\footnotesize\renewcommand{\arraystretch}{.98}\setlength{\tabcolsep}{3.1pt}}

\begin{table*}[!t]
% ===== tab_profile =====
\begin{minipage}[t]{\columnwidth}\vspace{0pt}
\caption{Cell, radio and timing parameters}
\label{tab:profile}
\tblsetup
\begin{tabular*}{\columnwidth}{@{\extracolsep{\fill}}lrr@{}}
\toprule
\textbf{Cell parameter} & \textbf{100\,MHz} & \textbf{40\,MHz}\\
\midrule
Center frequency (MHz) & 3700.02 & 3699.99\\
Physical resource blocks & 273 & 106\\
Active subcarriers & 3,276 & 1,272\\
Subcarrier spacing (kHz) & 30 & 30\\
Slot duration ($\mu$s) & 500 & 500\\
X300, transmit gain (dB) & 21.5 & 11.5\\
\midrule
\textbf{OAI gNB setting} & \textbf{Testbed} & \textbf{Default}\\
\midrule
UL and DL BLER, low / high & 1\% / 5\% & 5\% / 15\%\\
\texttt{pusch\_TargetSNRx10} & 170 & 200\\
\texttt{pucch\_TargetSNRx10} & 230 & 150\\
\texttt{maxMIMO\_layers} / \texttt{ul\_max\_mcs} & 1 / 28 & ---\\
X300, \texttt{min\_rxtxtime} (slots) & 6 & 2\\
X300, $K_1$ (slots) & 6--13 & ---\\
\midrule
\multicolumn{3}{@{}l}{\textbf{RFSoC-UE settings for the 100\,MHz cell}}\\
\midrule
SSB frequency & \multicolumn{2}{r}{3699.84\,MHz}\\
RF-ADC and RF-DAC & \multicolumn{2}{r}{4.9152\,GS/s, zone 2}\\
Decimation / interpolation & \multicolumn{2}{r}{$40\times$ / $40\times$}\\
Complex sample stream & \multicolumn{2}{r}{122.88\,MS/s, 16-bit I and Q}\\
FFT and IFFT length & \multicolumn{2}{r}{4,096 samples}\\
Prefix, first / other symbols & \multicolumn{2}{r}{352 / 288 samples}\\
FFT window start & \multicolumn{2}{r}{36 samples before CP end}\\
Special slot, DL / guard / UL & \multicolumn{2}{r}{6 / 4 / 4 symbols}\\
Additional PDSCH DM-RS position & \multicolumn{2}{r}{\texttt{pos1}}\\
Multi-tile targets, ADC / DAC & \multicolumn{2}{r}{360 / 480 samples}\\
\bottomrule
\end{tabular*}
\tabnote{Section~\ref{sec:timing} gives the scheduling offsets. SNR units are 0.1\,dB. The \texttt{ul} and \texttt{dl} BLER keys end in \texttt{\_bler\_target\_lower} and \texttt{\_bler\_target\_upper}.}
\end{minipage}\hfill%
% ===== tab_settings =====
\begin{minipage}[t]{\columnwidth}\vspace{0pt}
\caption{Example UE settings and connection status}
\label{tab:settings}
\tblsetup\renewcommand{\arraystretch}{1.30}
\begin{tabularx}{\columnwidth}{@{}>{\tleft}X@{}}
\toprule
\textbf{Subscriber and device settings}\\
\midrule
\ttfamily imsi = 001010000000201\\
\ttfamily key\phantom{i} = 00112233445566778899aabbccddeeff\\
\ttfamily opc\phantom{i} = ffeeddccbbaa99887766554433221100\\
\ttfamily apn\phantom{i} = internet\\
\ttfamily airplane\_mode = off\\
\ttfamily cpe\_mode = off\\
\midrule
\textbf{Band and carrier selection} (use one of the two frequency settings)\\
\midrule
\ttfamily band = n78\\
\ttfamily center\_mhz = 3700.02\\
\textit{or}\quad\texttt{frequencies\_mhz = [3700.02, 3699.99]}\\
\midrule
\textbf{Startup sequence for the 100\,MHz cell}\\
\midrule
\end{tabularx}\par\nointerlineskip
\begin{tabularx}{\columnwidth}{@{}>{\tleft}p{.34\columnwidth}>{\tleft}X@{}}
Launch via SSH & \texttt{ue20 start}\\
OLED, line 1 & \texttt{5G ON 100MHz}\\
OLED, line 2 & \texttt{192.0.2.21} (example address)\\
Service status & \texttt{READY} (begin traffic)\\
\bottomrule
\end{tabularx}
\tabnote{The configuration uses illustrative syntax. Subscriber values and the IP address are fictitious. The center frequencies are those of the tested cells.}
\end{minipage}
\end{table*}

%% file: appendix/C-ue-configuration-and-features.tex
\subsection{UE Configuration and Feature Coverage}
\label{app:settings}
\textbf{Subscriber and carrier selection.}
Table~\ref{tab:profile} summarizes the cell, radio and timing parameters, and Table~\ref{tab:settings} illustrates how we configure a UE for a private n78 cell. The IMSI, authentication key, OPc and APN must agree with the subscriber profile provisioned in the core. In our implementation the software subscriber module stores the credentials on the SD card without a secure element.

We may restrict the search to one center frequency or supply a list of candidate carriers. In our experiments, 3700.02\,MHz identifies the 100\,MHz cell and 3699.99\,MHz the 40\,MHz cell (Table~\ref{tab:profile}). In either case we load the same bitstream, firmware and executable. The bandwidth follows from the configuration of the serving cell.

\textbf{Connection status.}
In the example configuration, the OLED displays the connection state and bandwidth on the first line and the assigned IP address on the second (Fig.~\ref{fig:test}(b)). Since the address may appear before the PL and R5 take over slot processing, we wait for \texttt{ue20} to signal this transition with \texttt{READY} before initiating traffic (Appendix~\ref{app:traces}).

\textbf{Sampling and synchronization.}
For the 100\,MHz cell, the converters operate at 4.9152\,GS/s and the complex baseband at 122.88\,MS/s. In conjunction with digital mixing, we decimate the received samples by 40 and interpolate the transmit samples by 40. After reconfiguration, we restore the converter latencies through multi-tile synchronization.

Once the UE acquires the cell, the PL forwards the resource elements for SSB measurements to the A53. To check for a residual frequency offset with an external reference at each endpoint, we take the median over 50 SSB occasions once after acquisition. In acceptance, the estimate fell within the 10\,Hz threshold and required no correction. Continuous receive timing correction was disabled.

\textbf{Data movement and buffering.}
We use two DMA cores at 150\,MHz to maintain four unidirectional queues in PS DDR4. Each queue comprises 8\,KiB slots. On ring~A, 2,048 slots carry records from the PL to the A53 and 512 carry records in the reverse direction. The PL delivers slot ticks and downlink assignments to the R5 through ring~R, which has 256 slots. The R5 uses these records to issue jobs to the PL through ring~S, which has 16 slots.

In PL DDR4 we reserve 64 and 256\,KiB for the two queues holding uplink data pending a grant. Readback and a CRC verify the packing table supplied by OAI. For retransmissions we allocate a separate 32\,KiB buffer to each of the 16 uplink HARQ processes to retain its assembled MAC PDU.

\textbf{Feature coverage.}
Only the downlink exercised 256-QAM over the air. On the uplink, live tests covered 64-QAM and PUCCH formats~0 and~2, with format~2 limited by the implementation to 11 bits. We tested uplink 256-QAM generation, PUCCH format~1 and sounding reference signals on the bench. The UE omits PUCCH formats~3 and~4, uplink control information on PUSCH, PUSCH frequency hopping, DFT-spread OFDM, interleaved resource block mapping, phase-tracking reference signals and code-block groups. It supports one spatial layer and lacks carrier aggregation, bandwidth-part switching, mobility measurements and handover.

%% file: appendix/D-verification-and-measurements.tex
\subsection{Verification and Extended Measurements}
\label{app:traces}
\textbf{Attachment and activation.}\label{sec:service}
With Linux running, we measured two intervals from launch of the final bundle. All 18 launches yielded an IP address in 35--36\,s (median 36\,s). For the 17 recorded \texttt{READY} indications, the interval was 59--106\,s (median 72\,s). Including an unattended restart of the board, we measured 252\,s to \texttt{READY}.

Across the revisions tested, IP assignment took 35--36\,s in 57 of 58 successful starts and 66\,s in one. Three attempts failed during a faulty gNB startup and two were interrupted during cell search. The service measurements exclude the three uplink blocks lost at each attachment before activation of the PL.

\begin{table*}[!t]
% ===== tab_groups =====
\begin{minipage}[t]{\columnwidth}\vspace{0pt}
\caption{Post-route FPGA resources by function}
\label{tab:groups}
\tblsetup\renewcommand{\arraystretch}{1.12}\setlength{\tabcolsep}{1.6pt}
\begin{tabular*}{\columnwidth}{@{\extracolsep{\fill}}lrrrrr@{}}
\toprule
\textbf{Function} & \textbf{LUT} & \textbf{FF} & \textbf{BRAM} & \textbf{URAM} & \textbf{DSP}\\
\midrule
PUSCH chain & 45,097 & 37,421 & 12.5 & 17 & 61\\
PDSCH back end & 38,496 & 54,914 & 139.5 & 8 & 18\\
OFDM and timing & 27,180 & 45,394 & 75 & 16 & 80\\
PDSCH front end & 26,549 & 29,403 & 32.5 & 19 & 72\\
DDR4 interface & 23,990 & 37,649 & 25.5 & 0 & 3\\
MAC assembly & 22,449 & 26,335 & 15 & 1 & 19\\
PDCCH & 20,076 & 20,580 & 18.5 & 0 & 27\\
DMA and routing & 19,859 & 34,654 & 26 & 0 & 3\\
UL control and SRS & 11,455 & 17,363 & 11 & 0 & 43\\
RF interface & 8,976 & 6,124 & 0 & 0 & 0\\
CSI measurements & 5,061 & 3,591 & 4.5 & 0 & 39\\
Register interface & 5,010 & 6,613 & 0 & 0 & 0\\
FIFOs and crossings & 7,279 & 14,814 & 103.5 & 0 & 0\\
Other & 705 & 1,298 & 57.5 & 0 & 0\\
\midrule
Entire design & 262,182 & 336,153 & 521 & 61 & 365\\
\bottomrule
\end{tabular*}
\end{minipage}\hfill%
% ===== tab_trials =====
\begin{minipage}[t]{\columnwidth}\vspace{0pt}
\caption{Single-layer TCP throughput by trial (Mbit/s)}
\label{tab:trials}
\tblsetup\setlength{\tabcolsep}{2pt}
\begin{tabular*}{\columnwidth}{@{\extracolsep{\fill}}llrrrr@{}}
\toprule
\textbf{UE} & \textbf{Link} & \textbf{Trial 1} & \textbf{Trial 2} & \textbf{Trial 3} & \textbf{Trial 4}\\
\midrule
\multicolumn{6}{@{}l}{\band{100\,MHz, one layer}}\\
RFSoC-UE & DL & 208.9 & 165.5 & 173.0 & 189.9\\
 & UL & 54.8 & 54.0 & 60.5 & ---\\
Commercial UE & DL & 236.2 & 259.4 & 285.2 & ---\\
 & UL & 66.2 & --- & --- & ---\\
X300 & DL & 239.3 & 250.7 & 265.2 & ---\\
 & UL & 18.3 & 31.8 & 18.7 & ---\\
\midrule
\multicolumn{6}{@{}l}{\band{40\,MHz, one layer}}\\
RFSoC-UE & DL & 132.1 & 133.8 & 132.9 & ---\\
 & UL & 26.4 & 26.0 & --- & ---\\
Commercial UE & DL & 122.3 & 126.7 & 125.5 & ---\\
 & UL & 25.8 & 25.9 & --- & ---\\
X300 & DL & 99.8 & 103.4 & 103.8 & ---\\
 & UL & 19.7 & 17.1 & 19.0 & ---\\
\bottomrule
\end{tabular*}
\tabnote{Means in Fig.~\ref{fig:tcp}(a) weight trials equally. The last download for RFSoC-UE and the commercial UE lasted 108\,s at 100\,MHz and 38\,s at 40\,MHz. All other RFSoC-UE and commercial UE trials lasted 30\,s. At 40\,MHz, the RFSoC-UE downlink mean includes the 38\,s download with concurrent ping probes, whereas the X300 mean uses three 30\,s downloads. Restricting both means to the 30\,s trials gives 132.95 and 102.33\,Mbit/s, respectively, from the displayed rates. Dashes indicate unused trial columns.}
\end{minipage}
\end{table*}

\textbf{Verification criteria.}
In shadow execution we compare the PL and OAI on each PDCCH grant list, the PDSCH transport blocks decoded over at least ten minutes and a checksum per uplink symbol. The R5 dispatch test checks for late or duplicate jobs and loss of connectivity. We recorded three exceptions to the throughput and attachment criteria in early control-channel integration and three in the initial release.

\textbf{Memory and processing time.}
Table~\ref{tab:groups} attributes 52 of the 61 occupied UltraRAMs to the PDSCH front end, OFDM and timing logic, and PUSCH chain. In RTL co-simulation at 245.76\,MHz we measured 5,847--6,734 cycles ($23.8$--$27.4\us$) for a search over three to four PDCCH candidates and $164\us$ for 36. Grid readout ($188\us$) overlapped equalization ($191\us$) for the largest simulated PDSCH job.

With early termination enabled, the SD-FEC decoders can stop before the limit of 63 iterations per code block. Taking the maximum over the code blocks of each transport block in acceptance gave a median of three iterations and a 99th percentile of six. In a separate test build, HLS estimated 444--580 cycles at 122.88\,MHz ($3.6$--$4.7\us$) for uplink packing decisions alone, excluding payload reads, coding and waveform generation.

\textbf{Slot and block records.}
A missing transport block may reflect rejection of the job before decoding. We therefore record admission and decoding separately. The PL logs the frame and slot indices, sample counter at slot start and counts of late and dropped jobs. For each scheduled uplink signal we record transmission, rejection or delay.

For each registered downlink transport block we obtain a 64-byte decoding result, a 64-byte channel measurement and a 32-byte end-of-slot marker from the PL. The A53 writes two 48-byte records per block and logs assignments and receiver configurations separately. From record counts and serialized lengths we estimate 4.9--5.8\,Mbit/s of PL record payload across all record types during acceptance traffic, or 11.4--12.3\,Mbit/s on ring~A including frame headers but excluding DMA descriptors. The log writer used 1.98\% of one A53 core, excluding receive-thread processing. We did not run a control with logging disabled.

\textbf{Unidirectional traffic.}
Table~\ref{tab:trials} reports the individual TCP throughputs from which we computed the means in Fig.~\ref{fig:tcp}(a). With downlink-only UDP traffic at 100\,MHz, RFSoC-UE completed three of four runs at \rate{200} and neither of two at \rate{250}. At \rate{225}, RFSoC-UE and the X300 each completed all three 60\,s runs. For an offered uplink load of \rate{60}, the server received \rate{57.4} from RFSoC-UE over 60\,s and \rate{38.5} from the X300 over 30\,s.

The A53 cores deliver downlink packets and prepare uplink data. In the separate bidirectional UDP tests of Section~\ref{sec:cpu}, the core running the traffic applications was at least 99.9\% busy. Although A53 processing may constrain throughput, these measurements neither explain individual disconnects nor establish sustained operation at \rate{225}.

\textbf{X300 at 40\,MHz.}
For a PDSCH transmission in the first downlink slot of a TDD period, the X300 can return HARQ feedback in the full uplink slot of the following period. The offsets to the first two full uplink slots are four and nine slots, of which only the latter lies in the $K_1$ range configured by the DU (Section~\ref{sec:timing}). Counting the three downlink slots and the special slot in each period gives 2,048 downlink opportunities per 1.28\,s report. At full load, the largest number of downlink transport blocks scheduled in any such interval was 2,045 for each UE.

For the same number of data resource elements, however, the X300 receives fewer coded bits than RFSoC-UE. MCS 28 in the 64-QAM table used for the X300 and MCS 27 in the 256-QAM table used for RFSoC-UE specify the same target code rate of 948/1024~\cite{timing}. The ratio of the measured TCP downlink rates, 102.3/132.9 $\approx$ 0.77, closely follows the ratio of the coded bits per modulation symbol, 6/8.

The X300 recorded 53 late bursts and one deadline miss in one session. Its one-second TCP uplink rates ranged from zero to \rate{37}. In separate UDP transfers, the X300 received \rate{105.8} of the \rate{150} offered downlink, and the server received \rate{32.2} of the \rate{40} offered uplink.